\documentclass[11pt]{article}
\usepackage[margin=1in]{geometry}
\usepackage{amsmath,amssymb,amsthm,mathtools}
\usepackage{tikz,booktabs}
\usepackage[hidelinks]{hyperref}
\input{paperkit}

\newtheorem{theorem}{Theorem}[section]
\newtheorem{lemma}[theorem]{Lemma}
\newtheorem{corollary}[theorem]{Corollary}
\newtheorem{proposition}[theorem]{Proposition}
\theoremstyle{definition}
\newtheorem{definition}[theorem]{Definition}

\newcommand{\qs}{q^{*}}
\newcommand{\cost}{\operatorname{cost}}
\newcommand{\eps}{\varepsilon}
\newcommand{\OPT}{\mathrm{OPT}}
\newcommand{\bb}{\bar\beta}
\newcommand{\G}{\mathcal G}
\newcommand{\Val}{V}
\newcommand{\K}{\mathcal K}
\title{An EPTAS for Comparing Clusterings with Prescribed Cluster Sizes}
\author{%
  JiYe Liu\thanks{ORCID 0009-0006-4765-0053} \\
  School of Artificial Intelligence\\
  Tianjin University\\
  Tianjin 300354, China\\
  \texttt{jayliu@tju.edu.cn}
  \and
  Wenkai Wang\thanks{ORCID 0000-0003-1702-1871} \\
  School of Artificial Intelligence\\
  Tianjin University\\
  Tianjin 300354, China\\
  \texttt{wkwang@tju.edu.cn}
  \and
  Qiang Tian\thanks{ORCID 0000-0002-6641-3639} \\
  School of Computer and Information Engineering\\
  Tianjin Normal University\\
  Tianjin 300384, China\\
  \texttt{tianqiang@tjnu.edu.cn}
  \and
  Wenjun Wang\thanks{Corresponding author. ORCID 0009-0009-3547-6061} \\
  School of Artificial Intelligence\\
  Tianjin University\\
  Tianjin 300354, China\\
  \texttt{wjwang@tju.edu.cn}
}
\date{}
\begin{document}
\maketitle
\begin{abstract}
The number of pairs of points on which two clusterings disagree, the distance behind the Rand index, is determined by their contingency table.
We study its minimum over all contingency tables with prescribed cluster sizes: the distance between two clusterings of which only the size profiles are known, and equivalently the edit distance between two unlabelled disjoint unions of cliques.
The underlying maximization of the sum of squares over a transportation polytope is a classical problem, known to be strongly NP-hard; for the minimization no approximation scheme was known.
We give an efficient polynomial-time approximation scheme: a $(1+\varepsilon)$-approximate table is found in time $2^{\mathrm{poly}(1/\varepsilon)}$ times a polynomial in the binary input length.
The scheme works for the excess $\frac12(\sum_i\lambda_i^\alpha+\sum_j\mu_j^\alpha)-\max\sum_{ij}x_{ij}^\alpha$ for every fixed $\alpha>1$, the Tsallis analogue of the variation of information of a coupling, and, since the problem is strongly NP-hard, no FPTAS exists unless $\mathrm P=\mathrm{NP}$.
The proof charges every rounding error to the cost of the cell where it occurs, and combines a configuration integer program with a totally unimodular flow for the cells whose cost may vanish.
For the quadratic case we also give an exact algorithm with running time $2^{O(\sqrt{q})}$ plus a polynomial, where $q$ is the distance itself, and an explicit embedding of the resulting metric space into $\ell_1$ of dimension $O(\sqrt n)$ with distortion less than $2$, whose Euclidean distortion $O(n^{1/4})$ is of optimal order; the distortion bounds are formalized in Lean.
\end{abstract}
\section{Introduction}\label{sec:intro}

Two clusterings $P$ and $Q$ of the same $n$ points \emph{disagree} on a pair of points if one of them puts the pair in a common cluster and the other separates it.
The number of such pairs is the distance behind the Rand index, and it equals half the Mirkin metric \cite{rand1971objective,mirkin1996mathematical,meila2007comparing}.
If $X=(x_{ij})$ is the contingency table of the two clusterings, $x_{ij}=|P_i\cap Q_j|$, and $\lambda_i=|P_i|$, $\mu_j=|Q_j|$ are the cluster sizes, then
\begin{equation}\label{eq:cost}
\cost(X)\;=\;\tfrac12\Bigl(\sum_i\lambda_i^2+\sum_j\mu_j^2\Bigr)-\sum_{i,j}x_{ij}^2 .
\end{equation}

This paper studies the smallest value this distance can take when only the cluster sizes are known.
Given two partitions $\lambda,\mu$ of the integer $n$, let $T(\lambda,\mu)$ be the set of non-negative integer matrices with row sums $\lambda$ and column sums $\mu$, and define the \emph{profile distance}
\[
\qs(\lambda,\mu)\;=\;\min_{X\in T(\lambda,\mu)}\cost(X).
\]
It is the least disagreement that two clusterings with these cluster sizes can have, and hence a lower bound on the distance between any two such clusterings.
Equivalently, it is the graph edit distance between two unlabelled disjoint unions of cliques, and it is a metric on the partitions of $n$ (Proposition~\ref{prop:graph}).

The maximization hidden in $\qs$ is a long-standing problem in classification.
An index of agreement between two clusterings is usually normalized by the largest value it can take for the given cluster sizes, so that the value $1$ means the best agreement the sizes allow.
For the Rand index this requires the maximum of $\sum_{ij}x_{ij}^2$ over tables with prescribed margins, which Hubert and Arabie called ``a very difficult problem of combinatorial optimization'' \cite{hubert1985comparing}.
Their adjusted Rand index replaces the maximum of $\sum_{ij}\binom{x_{ij}}{2}$ by the upper bound $\frac{1}{2}\bigl(\sum_i\binom{\lambda_i}{2}+\sum_j\binom{\mu_j}{2}\bigr)$, and the error of this replacement is exactly $\qs(\lambda,\mu)/2$.
So $\qs$ measures how far the standard normalization is from the true one, and it is the small quantity, not the maximum, that has to be computed accurately.
Lerman and Peter described the exact maximization as ``very difficult---and even quasi-impossible---to resolve'' \cite{lerman1988structure}, and Messatfa observed that ``[f]or practical problems, no methods exist which guarantee an exact optimal solution'' \cite{messatfa1990maximal}.
The work that followed produced exponential-time exact procedures, integer programming formulations, heuristics, and a closed form for two clusters against two \cite{lerman1988structure,messatfa1990maximal,messatfa1992algorithm,brusco2008binary,steinley2015note,chacon2021explicit}, but no approximation guarantee; guarantees for the maximum came only recently, from the work on entropy couplings discussed next.
The same maximization is the minimum-entropy coupling problem for the R\'enyi entropy of order two, $H_2(p)=-\log\sum_zp_z^2$, applied to the coupling $X/n$, and in that form it is known to be strongly NP-hard \cite{kovacevic2015entropy}.
For $\qs$ itself, a factor-$2$ approximation follows from an elementary argument (Section~\ref{sec:quad}), and we are not aware of any approximation scheme or of any better constant.

An approximation of the maximum does not help.
When $\lambda$ and $\mu$ are close, $\qs$ is much smaller than $\max_X\sum_{ij}x_{ij}^2$, so a $(1-\eps)$-approximate maximum can be off from $\qs$ by an arbitrary factor.
The maximum itself is now well understood: the greedy coupling is within an additive constant of the minimum R\'enyi entropy \cite{ma2025efficient,yadav2025approximation}, which for $\alpha=2$ is a constant factor for the maximum, and, in independent concurrent work, an additive EPTAS for the R\'enyi entropy of every positive rational order and any number of marginals \cite{wang2026approximation} approximates the maximum within a factor $1-\eps$ for rational $\alpha>1$.
Writing $V^*$ for the maximum, such a scheme yields a table of cost at most $\qs+\eps V^*=(1+\eps\,V^*/\qs)\,\qs$.
This is a multiplicative scheme for $\qs$ on instances where $V^*/\qs$ is bounded, and a faster one than ours, but the ratio $V^*/\qs$ is unbounded: it is about $m$ already for $\lambda=(m+1)$ and $\mu=(m,1)$.
The instances with small $\qs$ are the ones where the two size profiles are close, which is where a distance is most often needed.
A multiplicative guarantee for $\qs$ has to be obtained on the minimization side.

\paragraph{Results.}
Throughout, the input lists every part of $\lambda$ and $\mu$ in binary, and $L$ is its length; $n$ may be exponential in $L$.
Our scheme is not specific to squares.
For $\alpha>1$ let $\cost_\alpha(X)=\frac12\bigl(\sum_i\lambda_i^\alpha+\sum_j\mu_j^\alpha\bigr)-\sum_{ij}x_{ij}^\alpha$ and $\qs_\alpha(\lambda,\mu)=\min_{X\in T(\lambda,\mu)}\cost_\alpha(X)$, so that $\qs=\qs_2$.
Up to the factor $\frac12(\alpha-1)n^\alpha$, $\cost_\alpha(X)$ is $2S_\alpha(U,V)-S_\alpha(U)-S_\alpha(V)$ for the Tsallis entropy $S_\alpha$ of the coupling $X/n$ and of its marginals, the order-$\alpha$ analogue of the variation of information between two clusterings.

\begin{theorem}[approximation scheme]\label{thm:eptas}
Fix $\alpha>1$ such that $x^\alpha$ can be approximated in polynomial time, for instance any rational $\alpha>1$.
For every $\eps\in(0,1]$ there is an algorithm that, given $\lambda,\mu\vdash n$, outputs a table $X\in T(\lambda,\mu)$ with $\cost_\alpha(X)\le(1+\eps)\,\qs_\alpha(\lambda,\mu)$ in time $2^{\tilde O_\alpha(\eps^{-1-3/\min(1,\alpha-1)})}\cdot L^{O(1)}$.
In particular $\qs$ admits an EPTAS.
\end{theorem}

The guarantee is uniform over all instances, whatever the ratio $V^*/\qs_\alpha$; the exponent is $\tilde O_\alpha(\eps^{-4})$ for $\alpha\ge2$ and degrades as $\alpha\to1$.
Theorem~\ref{thm:eptas} is a classification result and not a practical algorithm; in practice the $2$-approximation of Theorem~\ref{thm:param} runs in near-linear time.
We also give a self-contained scheme with running time $(L/\eps)^{O_\alpha(\eps^{-2/\min(1,\alpha-1)}\log(1/\eps))}$ that uses only a sweep dynamic program.

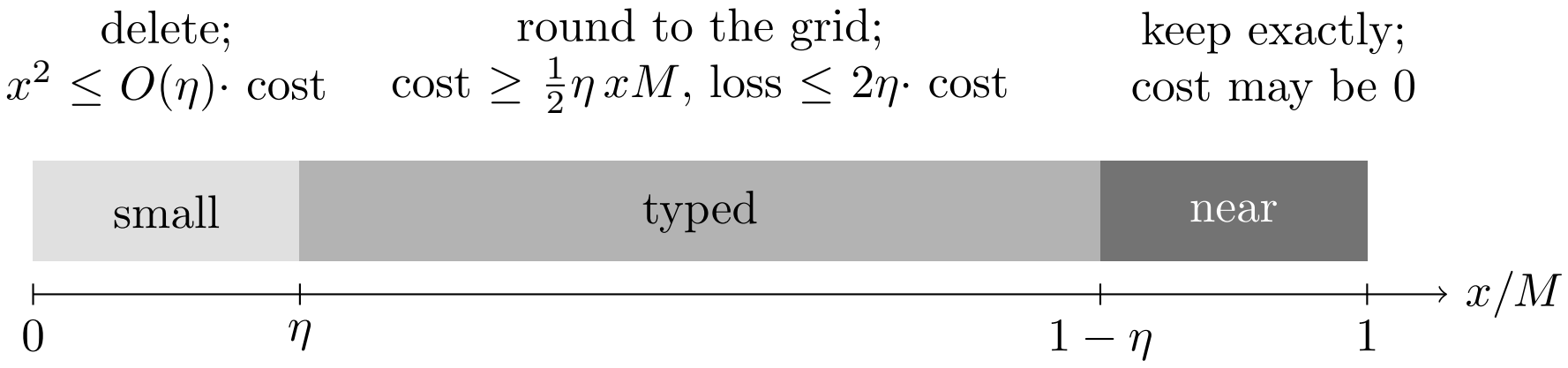
\begin{figure}[t]
\centering
\begin{tikzpicture}[x=1cm,y=1cm,font=\small]
\draw[->] (0,0)--(10.6,0) node[right]{$x/M$};
\draw (0,-.08)--(0,.08) node[below=4pt]{$0$};
\draw (2,-.08)--(2,.08) node[below=4pt]{$\eta$};
\draw (8,-.08)--(8,.08) node[below=4pt]{$1-\eta$};
\draw (10,-.08)--(10,.08) node[below=4pt]{$1$};
\fill[black!12] (0,.25) rectangle (2,1.0);
\fill[black!30] (2,.25) rectangle (8,1.0);
\fill[black!55] (8,.25) rectangle (10,1.0);
\node at (1,.62){small};\node at (5,.62){typed};\node[white] at (9,.62){near};
\node[align=center,text width=2.6cm] at (1,1.75){delete;\\ $x^2\le O(\eta)\cdot$ cost};
\node[align=center,text width=5cm] at (5,1.75){round to the grid;\\ cost $\ge\frac12\eta\,xM$, loss $\le2\eta\cdot$ cost};
\node[align=center,text width=3cm] at (9.3,1.75){keep exactly;\\ cost may be $0$};
\end{tikzpicture}
\caption{Every cell of a contingency table carries its own non-negative cost. The errors made at small and typed cells are absorbed by the cost of the same cell; near cells are kept exactly and incur no error. Here $x$ is the value of the cell and $M$ the larger of its row and column sums; the bounds are those for $\alpha=2$.}\label{fig:cells}
\end{figure}

\paragraph{Why the minimization side is approachable.}
The cost of a table is a sum of non-negative costs of its cells, $\cost(X)=\sum_{ij}c_{ij}$ with $c_{ij}=\frac12x_{ij}(\lambda_i-x_{ij})+\frac12x_{ij}(\mu_j-x_{ij})$: each cell pays for the pairs it separates from the rest of its row and of its column.
An error made at a cell can therefore be charged to the cost of that cell, never to the large quantity $\sum_{ij}x_{ij}^2$.
This works for cells that are small or of intermediate size relative to their row and column (Figure~\ref{fig:cells}).
It fails for a cell that nearly fills its row and its column, whose cost may vanish; such cells have to be reproduced exactly, and the main technical work of the paper is to do so inside a fixed-dimension integer program, where the standard remedy of rounding a fractional solution at a small loss is not available.
We handle this with a totally unimodular flow for these cells, coupled to the integer program through a number of constraints that is independent of the input.

Theorem~\ref{thm:eptas} is the strongest type of approximation scheme the problem admits.
For every $\alpha>1$, deciding whether $\qs_\alpha(\lambda,\mu)\le Q$ is strongly NP-hard, already when all parts of $\lambda$ are equal, and consequently $\qs_\alpha$ has no FPTAS unless $\mathrm P=\mathrm{NP}$ (Section~\ref{sec:hardness}).
The hardness of the underlying maximization is due to \cite{kovacevic2015entropy}; the exclusion of an FPTAS follows by integrality when $\alpha$ is an integer and needs a gap argument otherwise.
The dependence on $\eps$ cannot be made subexponential in $\sqrt{1/\eps}$: under ETH, no $(1+\eps)$-approximation for $\qs_\alpha$ runs in time $2^{O((1/\eps)^{1/2-\delta})}L^{O(1)}$ for any $\delta>0$ (Proposition~\ref{prop:eth}), so a running time exponential in a power of $1/\eps$ is unavoidable; a gap remains between the excluded power $1/2$ and the power $4$ of Theorem~\ref{thm:eptas}.

\begin{theorem}[exact algorithms and a fast $2$-approximation]\label{thm:param}
\textup{(i)} $\qs(\lambda,\mu)$ can be computed exactly in time $L^{O(1)}+2^{O(\sqrt{\qs(\lambda,\mu)})}$.
\textup{(ii)} There is an explicit metric $B$ on partitions with $\qs\le B\le 2\qs-1$ for all $\lambda\ne\mu$, and the constant $2$ cannot be improved; $B$ and a table of cost at most $B$ are computed with $O(k\log k)$ arithmetic operations, $k$ being the number of parts.
\end{theorem}

Part~(i) rests on a linear kernel, $n\le2\qs$ after common parts are cancelled, and on a dynamic program whose states are integer partitions, an argument of the kind used by \cite{an2020complexity} for tree partitioning.
In contrast, under unary encoding the problem is $\mathrm W[1]$-hard in the number of parts of $\lambda$, by a direct reduction from bin packing (Corollary~\ref{cor:w1}).
So the problem is hard in the number of clusters but subexponentially tractable in the distance itself.

\begin{theorem}[geometry]\label{thm:geom}
Let $\mathcal K_n$ denote the partitions of $n$ with the metric $\qs$.
\textup{(i)} An explicit map embeds $\mathcal K_n$ into $\ell_1^d$ with $d<2\sqrt n$ and distortion less than $2$, and the same map has Euclidean distortion less than $2\sqrt2\,n^{1/4}$.
\textup{(ii)} Every embedding of $\mathcal K_n$ into a Hilbert space has distortion $\Omega(n^{1/4})$, so $c_2(\mathcal K_n)=\Theta(n^{1/4})$.
\textup{(iii)} $50/43\le c_1(\mathcal K_n)<2$ for all $n\ge7$.
\end{theorem}

Table~\ref{tab:results} summarizes the results.
\begin{table}[t]
\centering\small
\caption{Summary of results. $L$ is the binary input length, $k(\lambda)$ the number of parts of $\lambda$; results marked $\alpha=2$ concern $\qs$ only.}\label{tab:results}
\begin{tabular}{@{}lll@{}}
\toprule
Question & Result & Where\\
\midrule
$(1+\eps)$-approximation, every $\alpha>1$ & time $2^{\tilde O_\alpha(\eps^{-1-3/\min(1,\alpha-1)})}L^{O(1)}$ & Theorem~\ref{thm:eptas}\\
\quad by a sweep only & time $(L/\eps)^{O_\alpha(\eps^{-2/\min(1,\alpha-1)}\log(1/\eps))}$ & Theorem~\ref{thm:ptas}\\
FPTAS, every $\alpha>1$ & none unless $\mathrm P=\mathrm{NP}$ & Theorem~\ref{thm:hard}\\
Dependence on $\eps$, every $\alpha>1$ & no $2^{O((1/\eps)^{1/2-\delta})}L^{O(1)}$ under ETH & Proposition~\ref{prop:eth}\\
Parameter $k(\lambda)$, unary & $\mathrm W[1]$-hard, immediate from \cite{jansen2013bin} & Corollary~\ref{cor:w1}\\
Exact, $\alpha=2$ & $L^{O(1)}+2^{O(\sqrt{\qs})}$ & Theorem~\ref{thm:subexp}\\
$2$-approximation, $\alpha=2$ & $O(k\log k)$ operations, with certificate & Theorem~\ref{thm:sandwich}\\
$\ell_1$ embedding, $\alpha=2$ & dimension $<2\sqrt n$, distortion $<2$ & Theorem~\ref{thm:hook}\\
Euclidean distortion, $\alpha=2$ & $\Theta(n^{1/4})$ & Theorems~\ref{thm:hook}, \ref{thm:c2lower}\\
$\ell_1$ distortion, $\alpha=2$ & at least $50/43$ and less than $2$ for $n\ge7$ & Proposition~\ref{prop:c1}\\
\bottomrule
\end{tabular}
\end{table}

The embedding of part~(i) has an analysis of half a page, and the lower bound of part~(ii) uses a Hamming cube of dimension $\Theta(\sqrt n)$ and Enflo's theorem.
Parts (i) and (ii) of Theorem~\ref{thm:geom}, together with the metric property of $\qs$ and the inequalities $\qs\le B\le2\qs-1$, are formalized in Lean~4 with Mathlib.
The approximation schemes and the hardness results are not formalized.

\paragraph{Related work.}
\emph{Comparing partitions.}
The maximum of $\sum_{ij}x_{ij}^2$ under fixed margins was studied as the normalizing constant of the Rand index \cite{hubert1985comparing,lerman1988structure,messatfa1990maximal,messatfa1992algorithm,brusco2008binary,steinley2015note,chacon2021explicit}; these works give exact exponential-time methods, heuristics and special cases, and no approximation guarantee.
\emph{Minimum-entropy couplings.}
Maximizing $\sum_zp_z^\alpha$ over couplings is minimizing the R\'enyi entropy of order $\alpha>1$; it is strongly NP-hard for every $\alpha$ \cite{kovacevic2015entropy}.
For Shannon entropy, polynomial-time algorithms, among them the greedy coupling, are within an additive constant of the optimum \cite{cicalese2019minimum,compton2022tighter,compton2023minimum}, and so is the greedy coupling for R\'enyi entropies \cite{ma2025efficient,yadav2025approximation}; additive approximation schemes are known for Shannon entropy with a fixed number of marginals \cite{compton2026efficient} and for every positive rational R\'enyi order \cite{wang2026approximation}; all of these concern the entropy of the coupling, that is, the maximum, and not the excess that we approximate.
\emph{Approximation schemes with configurations.}
Mixed-integer programs with a bounded number of integer variables \cite{lenstra1983integer,kannan1987minkowski} are the engine of the EPTAS for scheduling on uniform machines \cite{jansen2010eptas}, which a support bound \cite{eisenbrand2006caratheodory} makes single exponential; sparsification lowers the exponent to $\tilde O(1/\eps)$ for makespan problems \cite{jansen2020closing}, and matching lower bounds under ETH are known there \cite{chen2018optimality}.
Section~\ref{sec:eptas} compares our scheme with this line of work.

\paragraph{Bibliographic note.}
All proofs are given in the paper.
The approximation schemes use from the literature only the integer programming algorithms of Lenstra and Kannan and standard facts about totally unimodular matrices; the lower bounds use the cited hardness results; the exact algorithm uses the growth of the partition function; and the three values of Proposition~\ref{prop:c1} are computer-assisted.
Preliminary versions of the results of Sections~\ref{sec:quad} and~\ref{sec:geom} and of the case $\alpha=2$ of Theorem~\ref{thm:hard}, with a different and much longer embedding, were circulated in the technical report \cite{liu2026clustergraph}, which also asked whether $\qs$ admits a PTAS.

\section{Technical overview}\label{sec:overview}

\paragraph{The cost of a table is a sum of cell costs.}
Write $x=x_{ij}$.
Splitting the constant in \eqref{eq:cost} along rows and columns gives
\begin{equation}\label{eq:cell}
\cost(X)=\sum_{i,j}c_{ij},\qquad c_{ij}=\tfrac12\,x(\lambda_i-x)+\tfrac12\,x(\mu_j-x)\;\ge\;0 .
\end{equation}
Each cell pays for the pairs it separates from the rest of its row and of its column.
This identity is the reason the minimization side is approximable: an error made at a cell can be charged to the cost of that cell, and no error is ever charged to the large quantity $\sum_{ij}x_{ij}^2$.

\paragraph{Three kinds of cells.}
We describe the case $\alpha=2$; for general $\alpha>1$ the cell cost becomes $\frac12x(\lambda_i^{\alpha-1}-x^{\alpha-1})+\frac12x(\mu_j^{\alpha-1}-x^{\alpha-1})$, the error parameter becomes $\eta^{\min(1,\alpha-1)}$, and nothing else changes in the structure of the argument.
Fix $\eta\in(0,\tfrac13]$ and let $M_{ij}=\max(\lambda_i,\mu_j)$.
A cell is \emph{small} if $x\le\eta M_{ij}$, \emph{near} if $x\ge(1-\eta)M_{ij}$, and \emph{typed} otherwise.
Each kind is handled by a different argument.
\begin{itemize}
\item A small cell satisfies $x^2\le\frac{2\eta}{1-\eta}\,c_{ij}$.
It can be deleted, and whatever replaces it costs at most an $O(\eta)$ fraction more than the cell itself.
\item A typed cell satisfies $c_{ij}\ge\frac12\eta\,xM_{ij}$.
Rounding $x$ down to a geometric grid of ratio $1+\eta^2/2$ loses at most $\eta^2x^2\le2\eta\,c_{ij}$.
\item A near cell can have cost close to zero, so no error can be charged to it.
But in an optimal table a near cell equals $\min(\lambda_i,\mu_j)$ and is the only cell above the small threshold in its row and in its column.
This follows from a $2\times2$ exchange that is valid for every strictly convex objective (Lemma~\ref{lem:exchange}); for squares it goes back to \cite[Lemme~6]{lerman1988structure}.
\end{itemize}
Figure~\ref{fig:cells} summarizes the three cases.
Call a partial table \emph{restricted} if every non-zero cell is either a near cell equal to the minimum and alone in its row and column, or a typed cell with a grid value.
Any partial table can be completed to a table in $T(\lambda,\mu)$ without decreasing $\sum x^2$.
Together with the three bounds above, the best restricted partial table determines $\qs$ within a factor $1+4\eta$ (for general $\alpha$, $1+4\eta^{\min(1,\alpha-1)}$).

\begin{figure}[t]
\centering
\begin{tikzpicture}[x=1cm,y=1cm,font=\small]
\draw[->] (-.4,0)--(10.4,0) node[right]{size};
\foreach \x in {9.6,8.9,8.1,7.6,6.9}{\fill (\x,0) circle (1.6pt);}
\foreach \x in {5.2,4.6,3.9,3.1,2.2,1.4,.7}{\draw (\x,0) circle (1.6pt);}
\draw[very thick] (6.1,-.35)--(6.1,.35) node[above]{current size $x$};
\draw[<->] (6.1,-.75)--(2.6,-.75) node[midway,below]{pending demands: values in $(\eta'x,\,x]$};
\draw[dashed] (2.6,-.75)--(2.6,.2);
\node[above] at (8.3,.15){processed};
\node[above] at (1.4,.15){to come};
\end{tikzpicture}
\caption{During the sweep, pending demands lie in a window of bounded ratio below the current size, so the state is a vector of $O_\eta(1)$ counts.}\label{fig:sweep}
\end{figure}
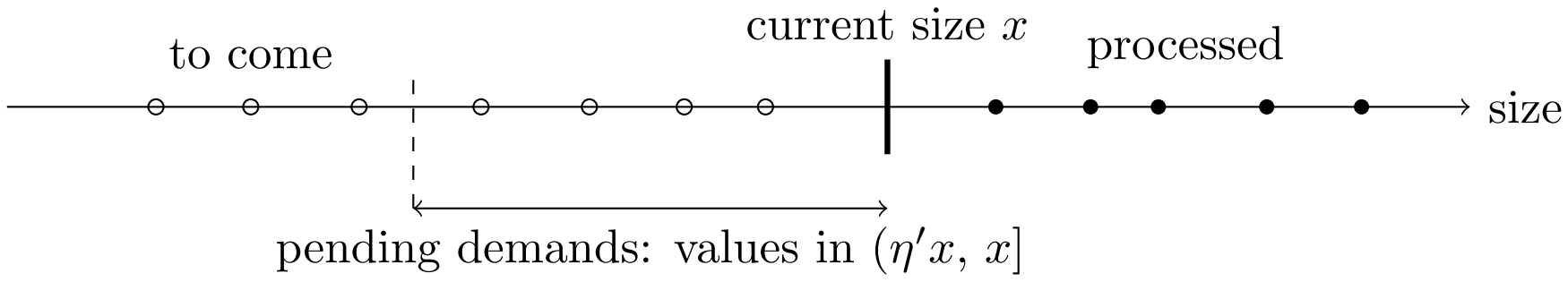

\paragraph{A sweep dynamic program gives a PTAS.}
Sort all parts of $\lambda$ and $\mu$ together in decreasing order and process them one at a time.
The larger endpoint of a typed cell announces a \emph{demand} for its value, and the smaller endpoint, met later, fulfils it.
A demand of value $v$ announced by a part of size $Q$ satisfies $v>\eta' Q$ for a constant $\eta'\approx\eta$, and it can only be fulfilled by a part of size at least $v$.
At any moment of the sweep the pending demands therefore lie in a window of ratio $1/\eta'$, which contains $O(\eta^{-2}\log(1/\eta))$ grid values.
Near cells need a single counter of pending reservations, because pairing any two unused parts yields a feasible cell whose value is the smaller of the two (Figure~\ref{fig:sweep}).

The state is a vector of counts over these classes, each count at most $k/\eta'$ for $k$ parts, which gives the running time $(L/\eps)^{O(\eps^{-2}\log(1/\eps))}$.
The arithmetic is on numbers of $\mathrm{poly}(\log n,1/\eps)$ bits, so the scheme is polynomial in the binary input length.

\paragraph{From the PTAS to an EPTAS.}
The exponent of the sweep comes from counting demands class by class.
The standard remedy is to aggregate: classify the parts by size, describe each part by a \emph{configuration} (the multiset of typed values it carries), and let an integer program choose how many parts of each class take each configuration.
The number of configurations depends only on $\eta$, so Lenstra's algorithm applies \cite{lenstra1983integer,kannan1987minkowski}.
This is the approach of Jansen for scheduling on uniform machines \cite{jansen2010eptas}.
Two obstacles keep it from applying directly.

The first is that near cells cannot be aggregated.
The value of a near cell between parts $a$ and $b$ is $\min(a,b)^2$ exactly, two parts of the same class contribute different values, and the cost of the cell may be zero, so an error of any size at a near cell is unaffordable.
To see the scale of the problem, let $\lambda$ and $\mu$ consist of $k$ parts of pairwise distinct sizes about $M$, and let them differ in two parts only, by one unit each.
Then $\qs=O(M)$, while an optimal table has $k-2$ near cells of zero cost and total value about $kM^2$.
Replacing a single one of these cells by a cell that is smaller by a factor $1+\rho$ loses about $2\rho M^2$, which exceeds $\qs$ by a factor of order $\rho M$.
So no rounding of near cells with a relative loss, however small, is compatible with a guarantee relative to $\qs$; this is the regime in which the cost is far below the maximum.
We therefore keep one continuous variable for every pair of parts and one for every part that is matched across a block boundary.
For fixed integer variables these form a bipartite degree-constrained flow whose constraint sets are laminar on each side, so the constraint matrix is totally unimodular and the linear program has an integral optimum.
The mixed-integer program has $f(\eta)$ integer variables and polynomially many continuous ones, and its continuous part is rounded without loss.
A support bound for integer programs with few constraints, in the style of \cite{eisenbrand2006caratheodory}, then shows that only $\mathrm{poly}(1/\eta)$ of the integer variables need to be non-zero, which brings the running time down to single exponential.
In Jansen's scheme the fractional part is rounded with a loss that the makespan absorbs; here there is nothing to absorb it.
The configuration program is thus only the frame: what makes it work for a cost that can vanish is that every lossy step is confined to typed and small cells and paid for by the cost of the same cell (Lemma~\ref{lem:cells}), while near cells are handled exactly by the flow.

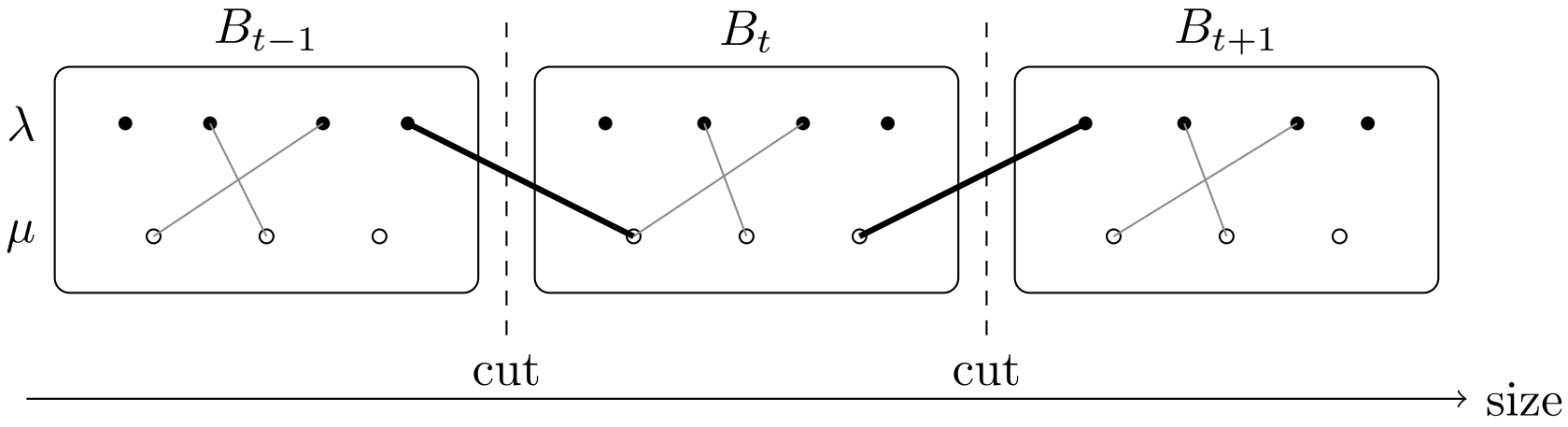
\begin{figure}[t]
\centering
\begin{tikzpicture}[x=1cm,y=1cm,font=\small]
\foreach \a/\b/\n in {0/3/{$B_{t-1}$},3.4/6.4/{$B_t$},6.8/9.8/{$B_{t+1}$}}{
  \draw[rounded corners=3pt] (\a,0) rectangle (\b,1.6);
  \node at ({(\a+\b)/2},1.85){\n};
}
\foreach \x in {.5,1.1,1.9,2.5,3.9,4.6,5.3,5.9,7.3,8.0,8.8,9.3}{\fill (\x,1.2) circle (1.4pt);}
\foreach \x in {.7,1.5,2.3,4.1,4.9,5.7,7.5,8.3,9.1}{\draw (\x,.4) circle (1.4pt);}
\draw[black!45] (1.1,1.2)--(1.5,.4) (1.9,1.2)--(.7,.4) (4.6,1.2)--(4.9,.4) (5.3,1.2)--(4.1,.4) (8.0,1.2)--(8.3,.4) (8.8,1.2)--(7.5,.4);
\draw[very thick] (2.5,1.2)--(4.1,.4);
\draw[very thick] (5.7,.4)--(7.3,1.2);
\draw[dashed] (3.2,-.3)--(3.2,2.0);\draw[dashed] (6.6,-.3)--(6.6,2.0);
\node[below] at (3.2,-.3){cut};\node[below] at (6.6,-.3){cut};
\node[left] at (0,1.2){$\lambda$};\node[left] at (0,.4){$\mu$};
\draw[->] (-.2,-.75)--(10,-.75) node[right]{size};
\end{tikzpicture}
\caption{Blocks of scales interact only through near cells that cross a cut (thick), and these are summarized by two integers per cut. Typed cells (thin) stay inside a block.}\label{fig:blocks}
\end{figure}

The second obstacle is that part sizes range over $\log n$ scales, while the number of configurations is bounded only within a bounded range of scales.
A shifting argument cuts the scales into blocks.
A typed cell whose cost is small compared with its value has endpoints that are close to each other, and is therefore cut by few families of cut points; weighing the two effects, among $O(1/\eta^2)$ shifted families of cut points of ratio $e^{O(1/\eta)}$ there is one for which deleting the typed cells it cuts loses at most an $O(\eta)$ fraction of the cost.
Near cells may still cross a cut, and they cannot be dropped.
But a near cell that crosses a cut has value equal to the square of its lower endpoint whichever part above the cut it is paired with (Figure~\ref{fig:blocks}).

The interaction between adjacent blocks is thus two integers, the numbers of crossing near cells in each direction, and a chain dynamic program over these interfaces combines the blocks.

\paragraph{Exact algorithms and geometry.}
The metric $B$ of Theorem~\ref{thm:param}(ii) compares the sorted sequences $\binom{\lambda_1}{2}\ge\binom{\lambda_2}{2}\ge\cdots$ and $\binom{\mu_1}{2}\ge\cdots$ in $\ell_1$.
The inequality $\qs\le B$ is witnessed by an explicit table, with $\min(\lambda_i,\mu_i)$ on the diagonal, and $B\le2\qs-1$ follows from a row-by-row inequality valid for every table.
All parts of a partition of $n$ beyond the first $\lfloor\sqrt n\rfloor$ are smaller than $\sqrt n$, so they can be recorded by fewer than $\sqrt n$ weighted column counts instead.
This realizes $B$ isometrically in $\ell_1$ of dimension less than $2\sqrt n$, which gives Theorem~\ref{thm:geom}(i).
The matching lower bound places a Hamming cube of dimension $\Theta(\sqrt n)$ inside $\mathcal K_n$ and applies Enflo's theorem \cite{enflo1970nonexistence}.

\section{Preliminaries}\label{sec:prelim}

\paragraph{Tables and costs.}
A partition $\lambda\vdash n$ is a multiset of positive integers, its \emph{parts}, with sum $n$.
For $\lambda,\mu\vdash n$ let $T(\lambda,\mu)$ be the set of non-negative integer matrices with row sums $\lambda$ and column sums $\mu$.
Fix a real $\alpha>1$ and write $\beta=\alpha-1$ and $\bb=\min(1,\beta)$.
The function $f(x)=x^\alpha$ is strictly convex and strictly increasing on $[0,\infty)$ with $f(0)=0$, hence superadditive: $f(a+b)\ge f(a)+f(b)$.
Throughout, the \emph{value of a cell} $(i,j)$ is its entry $x_{ij}$, and $x_{ij}^\alpha$ is its \emph{contribution}; the \emph{value of a table} is the sum of the contributions of its cells.
For $X\in T(\lambda,\mu)$ let $\Val(X)=\sum_{ij}x_{ij}^\alpha$ be its value and
\[
\cost_\alpha(X)=K-\Val(X),\qquad K=\tfrac{1}{2}\Bigl(\sum_i\lambda_i^\alpha+\sum_j\mu_j^\alpha\Bigr),\qquad \OPT=\qs_\alpha(\lambda,\mu)=\min_{X\in T(\lambda,\mu)}\cost_\alpha(X).
\]
For $\alpha=2$ this is the quantity $\qs$ of the introduction.

\paragraph{Couplings and entropies.}
Dividing a table by $n$ gives a coupling of the distributions $\lambda/n$ and $\mu/n$.
With the Tsallis entropy $S_\alpha(p)=(1-\sum_zp_z^\alpha)/(\alpha-1)$, a direct computation gives
\[
\cost_\alpha(X)=\tfrac{1}{2}(\alpha-1)\,n^\alpha\bigl(2S_\alpha(U,V)-S_\alpha(U)-S_\alpha(V)\bigr),
\]
where $(U,V)$ is distributed according to $X/n$.
Since $\Val$ is convex, its maximum over the transportation polytope is attained at a vertex, and the vertices of a transportation polytope with integer margins are integral \cite[Chapter~19]{schrijver1986theory}.
Optimizing over real couplings and over integer tables therefore gives the same value.

\paragraph{Cell costs.}
Because $\sum_jx_{ij}=\lambda_i$, we have $\lambda_i^\alpha-\sum_jx_{ij}^\alpha=\sum_jx_{ij}(\lambda_i^\beta-x_{ij}^\beta)$, and symmetrically for columns.
Summing over rows and columns gives the decomposition on which everything rests:
\begin{equation}\label{eq:cellalpha}
\cost_\alpha(X)=\sum_{i,j}c_{ij},\qquad c_{ij}=\tfrac{1}{2}\,x_{ij}\bigl(\lambda_i^\beta-x_{ij}^\beta\bigr)+\tfrac{1}{2}\,x_{ij}\bigl(\mu_j^\beta-x_{ij}^\beta\bigr)\;\ge\;0 .
\end{equation}
With $M_{ij}=\max(\lambda_i,\mu_j)$ it follows that
\begin{equation}\label{eq:celllower}
c_{ij}\;\ge\;\tfrac{1}{2}\,x_{ij}\bigl(M_{ij}^\beta-x_{ij}^\beta\bigr).
\end{equation}

\paragraph{Partial tables.}
A \emph{partial table} for $(\lambda,\mu)$ is a non-negative integer matrix $Y$ with row sums at most $\lambda$ and column sums at most $\mu$.

\begin{lemma}[completion]\label{lem:completion}
Every partial table $Y$ can be completed in time polynomial in $L$ to a table $X\in T(\lambda,\mu)$ with $X\ge Y$ entrywise, and then $\cost_\alpha(X)\le K-\Val(Y)$.
\end{lemma}
\begin{proof}
The residual row capacities and the residual column capacities have the same sum, so the north-west corner rule fills them; it creates fewer non-zero cells than there are parts.
The inequality holds because $f$ is increasing.
\end{proof}

\paragraph{Input and arithmetic.}
The input lists the parts of $\lambda$ and $\mu$ in binary; $L$ is its length and $k\le L$ is the total number of parts, so $\log n\le L$.
A table is represented by its non-zero cells; all tables we output have a number of them that is polynomial in $k$ and $1/\eps$.
We assume that $x^\alpha$ can be computed to $b$ bits in time polynomial in $\log x$ and $b$ for every positive integer $x$, which holds for every rational or algebraic $\alpha$.
When $\alpha$ is an integer all powers are integers and all our computations are exact.
Otherwise the algorithms use the powers only as objective coefficients, rounded down to $b=O(\log L+\log(1/\eps))$ fractional bits.
The following bound shows that this is enough; the details are in Section~\ref{sec:arith}.

\begin{lemma}\label{lem:optlower}
If $\lambda\ne\mu$ then $\OPT\ge\bb/4$.
\end{lemma}
\begin{proof}
If every non-zero cell of a table satisfied $x_{ij}=\lambda_i=\mu_j$, the table would be a matching of equal parts and $\lambda=\mu$.
So every table has a cell with $1\le x\le M-1$, where $M=M_{ij}$, and by \eqref{eq:celllower} its cost is at least $\frac12x\bigl((x+1)^\beta-x^\beta\bigr)$.
If $\beta\ge1$ then $(x+1)^\beta-x^\beta\ge1$.
If $\beta<1$ then by concavity $(x+1)^\beta-x^\beta\ge\beta(x+1)^{\beta-1}$, and $x(x+1)^{\beta-1}\ge\frac{x}{x+1}\ge\frac12$.
\end{proof}

\paragraph{The exchange lemma.}
The only structural fact about optimal tables that we use is the following.
For $\alpha=2$ it is essentially Lemme~6 of \cite{lerman1988structure}.

\begin{lemma}[exchange]\label{lem:exchange}
Let $X\in T(\lambda,\mu)$ have maximum value, and let $x=x_{ij}>0$.
If the other cells of row $i$ and the other cells of column $j$ are all smaller than $x$, then row $i$ or column $j$ has no other non-zero cell.
\end{lemma}
\begin{proof}
Suppose $a=x_{ij'}>0$ and $b=x_{i'j}>0$ with $j'\ne j$ and $i'\ne i$, and let $y=x_{i'j'}$.
By symmetry assume $a\le b$.
Replace $(x,a,b,y)$ by $(x+a,\,0,\,b-a,\,y+a)$.
All row and column sums are preserved and all entries stay non-negative.
The value changes by
\[
\bigl[f(x+a)-f(x)\bigr]-\bigl[f(b)-f(b-a)\bigr]+\bigl[f(y+a)-f(y)-f(a)\bigr].
\]
The third bracket is non-negative by superadditivity.
Since $x>b>b-a$ and $f$ is strictly convex, the first bracket is strictly larger than the second.
The value increases, a contradiction.
\end{proof}

\section{The quadratic case: a baseline and exact algorithms}\label{sec:quad}

Before turning to approximation schemes we record what elementary arguments give for $\alpha=2$: $\qs$ is a graph metric, it is within a factor $2$ of an explicit $\ell_1$ metric, and it admits a kernel, which leads to an exact algorithm that is subexponential in the distance.
None of this is used in Sections~\ref{sec:ptas} and~\ref{sec:eptas}; full proofs are in Appendix~\ref{app:quad}.
Throughout, $g(x)=\binom x2$, and the parts of a partition are listed in non-increasing order and padded with zeros: $\lambda_1\ge\lambda_2\ge\cdots$.

\subsection{A graph metric}

For $\lambda\vdash n$ let $G_\lambda$ be a graph on $n$ vertices that is a disjoint union of cliques of sizes $\lambda_1,\lambda_2,\dots$.

\begin{proposition}\label{prop:graph}
$\qs(\lambda,\mu)=\min_\sigma\bigl|E(G_\lambda)\,\triangle\,\sigma E(G_\mu)\bigr|$, the minimum being over all bijections $\sigma$ between the vertex sets.
In particular $\qs$ is a metric on the set $\K_n$ of partitions of $n$.
\end{proposition}
\begin{proof}
For a bijection $\sigma$ let $x_{ij}$ be the number of vertices in the $i$-th clique of $G_\lambda$ and the image of the $j$-th clique of $G_\mu$.
Then $X\in T(\lambda,\mu)$, every table arises in this way, and the two graphs share $\sum_{ij}g(x_{ij})$ edges.
The symmetric difference has $\sum_ig(\lambda_i)+\sum_jg(\mu_j)-2\sum_{ij}g(x_{ij})=\cost(X)$ edges, because $\sum_i\lambda_i=\sum_j\mu_j=\sum_{ij}x_{ij}$.
The triangle inequality holds for the size of a symmetric difference and is preserved by minimizing over $\sigma$.
\end{proof}

\subsection{A sandwich and a fast 2-approximation}

Define the \emph{block-energy distance}
\[
B(\lambda,\mu)=\sum_{i\ge1}\bigl|g(\lambda_i)-g(\mu_i)\bigr| .
\]

\begin{theorem}\label{thm:sandwich}
For all $\lambda\ne\mu\vdash n$,
\[
\qs(\lambda,\mu)\;\le\;B(\lambda,\mu)\;\le\;2\,\qs(\lambda,\mu)-1 .
\]
A table of cost at most $B(\lambda,\mu)$ can be computed with $O(k\log k)$ arithmetic operations.
The constant $2$ is best possible: for $\lambda=(2m)$ and $\mu=(m,m)$ one has $\qs=m^2$ and $B=2m^2-m$.
\end{theorem}

\paragraph{Proof idea.}
For the first inequality, put $\min(\lambda_i,\mu_i)$ on the diagonal and distribute the surpluses $\lambda_i-\mu_i>0$ of the rows over the deficits of the columns by the north-west corner rule.
A row with surplus $u$ has cost at most $\mu_iu+g(u)=g(\lambda_i)-g(\mu_i)$, and symmetrically for columns.
For the second, one shows that every table $X$ satisfies $B\le2\cost(X)-\sum_i(\lambda_i-\max_jx_{ij})-\sum_j(\mu_j-\max_ix_{ij})$, by comparing the sorted sequences $(g(\lambda_i))$ and $(g(\mu_j))$ with the multiset of all $g(x_{ij})$, and the two correction terms cannot both vanish when $\lambda\ne\mu$.
The algorithm outputs a feasible table together with the number $B$, which certifies $\lceil(B+1)/2\rceil\le\qs\le B$.

\subsection{Exact algorithms}

\begin{lemma}[cancellation and kernel]\label{lem:kernel}
If $\lambda$ and $\mu$ have a part of the same size $a$, removing one such part from each does not change $\qs$.
If $\lambda$ and $\mu$ have no part size in common, then $n\le2\,\qs(\lambda,\mu)$.
\end{lemma}
\begin{proof}
The first statement is proved in Appendix~\ref{app:quad}; for optimal tables it is Th\'eor\`eme~1 of Section~III.2 of \cite{lerman1988structure}.
For the second, use Proposition~\ref{prop:graph}.
For every $\sigma$, a vertex lies in a clique of size $\lambda_i$ in $G_\lambda$ and of size $\mu_j\ne\lambda_i$ in $\sigma G_\mu$, so its degrees differ and it is incident to an edge of the symmetric difference.
Each edge covers two vertices.
\end{proof}

\begin{theorem}\label{thm:subexp}
\textup{(a)} $\qs(\lambda,\mu)$ can be computed in time $2^{O(\sqrt n)}$.
\textup{(b)} $\qs(\lambda,\mu)$ can be computed in time $L^{O(1)}+2^{O(\sqrt{\qs(\lambda,\mu)})}$ from the binary encoding.
\end{theorem}
\begin{proof}
(a) Process the columns one at a time.
Since the objective is separable over cells and rows are distinguished only by their residual capacities, the best value attainable on the remaining columns depends only on the multiset of residual row capacities.
This multiset is a partition of the remaining mass, so there are at most $p(n)=2^{O(\sqrt n)}$ states per stage, where $p$ is the partition function \cite{erdos1942elementary}; this is the argument of \cite{an2020complexity}.
A transition from a state $R$ to a state $R'$, padded with zeros to equal length, fills the column with $R_i-R'_{\pi(i)}\ge0$ for a bijection $\pi$, and the best $\pi$ maximizes $\sum_i(R_i-R'_{\pi(i)})^2$, an assignment problem.
(b) Cancel common parts, which takes time polynomial in $L$, and apply (a) to the kernel of Lemma~\ref{lem:kernel}.
\end{proof}

Together with Corollary~\ref{cor:w1} below this gives a clean parameterized picture: the problem is $\mathrm W[1]$-hard in the number of clusters and subexponentially fixed-parameter tractable in the distance.
We do not know whether $2^{o(\sqrt n)}$ is possible; the known ETH lower bounds for packing problems are stated in the number of items or in the binary input length \cite{jansen2016bounding}, or in the number of bins under unary encoding \cite{jansen2013bin}, and do not seem to settle this.

\section{A PTAS by a sweep}\label{sec:ptas}

This section proves the following theorem.
It is weaker than Theorem~\ref{thm:eptas}, but its proof is short and self-contained, and Section~\ref{sec:eptas} builds on its two lemmas.

\begin{theorem}\label{thm:ptas}
Fix $\alpha>1$.
For every $\eps\in(0,1]$ a table $X\in T(\lambda,\mu)$ with $\cost_\alpha(X)\le(1+\eps)\OPT$ can be computed in time $(L/\eta)^{O_\alpha(\eta^{-2}\log(1/\eta))}$, where $\eta$ is $(\eps/8)^{1/\bb}$ rounded down to the reciprocal of an integer.
For $\alpha\ge2$ the exponent is $O(\alpha\,\eps^{-2}\log(1/\eps))$.
\end{theorem}

\subsection{Parameters and the three kinds of cells}

Fix a rational $\eta\in(0,\frac13]$ and let $\tau=\eta^{\bb}$, so that $\eta\le\tau$ and $\eta^\beta\le\tau$.
We assume throughout that $\tau\le\frac12$; for $\beta\ge1$ this is implied by $\eta\le\frac13$.
Fix a rational $\rho$ with
\begin{equation}\label{eq:rho}
\frac{\bb\eta^2}{2\alpha}\;\le\;\rho\;\le\;\frac{\bb\eta^2}{\alpha},
\end{equation}
so that $\alpha\rho\le\bb\eta^2$ and, since $\bb\le\alpha/2$, also $\rho\le\eta^2/2$.
Let $\eta'=\eta/(1+\rho)$.
A cell with value $x>0$ and $M=M_{ij}$ is \emph{small} if $x\le\eta M$, \emph{near} if $x\ge(1-\eta)M$, and \emph{typed} otherwise.
The \emph{grid} is $\G=\{\lceil(1+\rho)^t\rceil:t\in\mathbb Z_{\ge0}\}$.
For an integer $x\ge1$ let $\tilde x=\lceil(1+\rho)^t\rceil$ for the largest $t$ with $(1+\rho)^t\le x$.
As $x$ is an integer,
\begin{equation}\label{eq:grid}
\frac{x}{1+\rho}<\tilde x\le x .
\end{equation}
We use the elementary inequality
\begin{equation}\label{eq:elem}
1-(1-t)^\beta\;\ge\;\bb\,t\qquad(0\le t\le1),
\end{equation}
which holds because $(1-t)^\beta\le1-t$ for $\beta\ge1$ and $(1-t)^\beta\le1-\beta t$ for $\beta<1$.

\begin{lemma}[cells pay for their own errors]\label{lem:cells}
Let $X\in T(\lambda,\mu)$ and let $x=x_{ij}>0$, $c=c_{ij}$, $M=M_{ij}$.
\begin{enumerate}
\item[(a)] If the cell is small, then $x^\alpha\le\frac{2\tau}{1-\tau}\,c$.
\item[(b)] If the cell is typed, then $c\ge\frac12\bb\eta\,xM^\beta$, hence $x^\alpha\le\frac{2}{\bb\eta}\,c$ and $x^\alpha-\tilde x^\alpha\le2\eta\,c$.
\item[(c)] If $X$ is optimal and the cell is near, then $x=\min(\lambda_i,\mu_j)$ and all other non-zero cells of row $i$ and of column $j$ are small.
\end{enumerate}
\end{lemma}
\begin{proof}
(a) We have $x^\alpha=x\cdot x^\beta\le\eta^\beta xM^\beta\le\tau\,xM^\beta$, and by \eqref{eq:celllower} $c\ge\frac12(1-\eta^\beta)xM^\beta\ge\frac12(1-\tau)xM^\beta$.

(b) Since $x<(1-\eta)M$, \eqref{eq:celllower} and \eqref{eq:elem} give $c\ge\frac12xM^\beta\bigl(1-(1-\eta)^\beta\bigr)\ge\frac12\bb\eta\,xM^\beta$.
The second claim follows from $x^\alpha\le xM^\beta$.
For the third, \eqref{eq:grid} gives $x^\alpha-\tilde x^\alpha\le x^\alpha\bigl(1-(1+\rho)^{-\alpha}\bigr)\le\alpha\rho\,x^\alpha\le\frac{2\alpha\rho}{\bb\eta}\,c\le2\eta\,c$.

(c) The other cells of row $i$ sum to $\lambda_i-x\le M-x\le\eta M$, and likewise for column $j$.
As $\eta<\frac12$, each of them is smaller than $x\ge(1-\eta)M$.
By Lemma~\ref{lem:exchange}, row $i$ or column $j$ has no other non-zero cell; say row $i$.
Then $x=\lambda_i\le\mu_j$, so $x=\min(\lambda_i,\mu_j)$ and $M=\mu_j$.
Every other cell $(i',j)$ of column $j$ has value at most $\eta M=\eta\mu_j\le\eta M_{i'j}$ and is small.
\end{proof}

\subsection{Restricted partial tables}

\begin{definition}\label{def:restricted}
A partial table $Y$ is \emph{restricted} if every non-zero cell $y_{ij}$ is of one of two kinds:
\begin{itemize}
\item a \emph{near cell}: $y_{ij}=\min(\lambda_i,\mu_j)\ge(1-\eta)M_{ij}$, and row $i$ and column $j$ contain no other non-zero cell;
\item a \emph{typed cell}: $y_{ij}\in\G$ and $y_{ij}>\eta'M_{ij}$.
\end{itemize}
Let $S^*=K-\max\{\Val(Y):Y\text{ restricted}\}$.
\end{definition}

\begin{lemma}[sandwich]\label{lem:sandwich}
$\OPT\le S^*\le(1+4\tau)\OPT$.
\end{lemma}
\begin{proof}
The first inequality is Lemma~\ref{lem:completion}.
For the second, let $X$ be an optimal table.
Delete its small cells, keep its near cells, and replace every typed cell $x$ by $\tilde x$.
By \eqref{eq:grid} a typed cell satisfies $\tilde x>x/(1+\rho)>\eta'M$.
By Lemma~\ref{lem:cells}(c) a near cell equals the minimum and all other cells in its row and column are small, hence deleted.
The result $Y$ is therefore a restricted partial table, and
\[
K-\Val(Y)=\OPT+\sum_{\text{small}}x^\alpha+\sum_{\text{typed}}\bigl(x^\alpha-\tilde x^\alpha\bigr).
\]
By Lemma~\ref{lem:cells}(a) and $\tau\le\frac12$ each small cell contributes at most $4\tau c$, and by Lemma~\ref{lem:cells}(b) each typed cell contributes at most $2\eta c\le2\tau c$.
The cells are distinct, so by \eqref{eq:cellalpha} the two sums are at most $4\tau\OPT$.
\end{proof}

The assumption $\tau\le\frac12$ cannot be dropped: for $\lambda=(7)$, $\mu=(3,2,2)$, $\alpha=1.2$ and $\eta=\frac13$ one has $\tau\approx0.80$ and $S^*-\OPT\approx4.6\,\OPT$, more than $4\tau\,\OPT\approx3.2\,\OPT$.

\subsection{The sweep}

\begin{lemma}\label{lem:sweep}
A number $V^{\circ}$ and a partial table $Y^{\circ}$ with $\Val(Y^{\circ})\ge V^{\circ}\ge\max\{\Val(Y):Y\text{ restricted}\}$ can be computed in time $(L/\eta)^{O_\alpha(\eta^{-2}\log(1/\eta))}$ when the powers are computed exactly; with powers rounded to $b$ fractional bits, the guarantee becomes $\Val(Y^{\circ})\ge\max\{\Val(Y):Y\text{ restricted}\}-k^22^{-b}$ (Section~\ref{sec:arith}).
\end{lemma}

\paragraph{The dynamic program.}
Sort the parts of both sides together in non-increasing order of size, breaking ties arbitrarily, and process them in this order.
Of the two endpoints of a cell, the one processed first is its \emph{major} part, of size $Q$, and the other its \emph{minor} part, of size $P\le Q$.
The state consists of the following counts, for each of the two sides.
\begin{itemize}
\item \emph{Pending demands}, one count for each value $v\in\G$.
A demand of value $v$ is issued by a major part and stands for a typed cell of value $v$ whose minor part is on the other side and has not been processed yet.
\item \emph{Pending reservations}, a single count.
A reservation is issued by a major part and stands for a near cell whose minor part has not been processed yet.
\end{itemize}
A part of size $P$ takes one of four actions.
\begin{itemize}
\item[(i)] It does nothing.
\item[(ii)] It is paired with a pending reservation of the other side, and contributes $P^\alpha$.
\item[(iii)] It issues a reservation.
\item[(iv)] It fulfils some pending demands of the other side, of total value $A$, and issues new demands, each of a value $v\in\G$ with $v>\eta'P$, of total value $D$, subject to $A+D\le P$.
It contributes $\sum v^\alpha$ over the demands it fulfils.
\end{itemize}
Before a part of size $x$ is processed, the path is \emph{rejected} if some pending demand has $v>x$.
At the end no demand may be pending; reservations may remain unpaired.
$V^{\circ}$ is the maximum total contribution of a path that is not rejected.

\begin{proof}[Proof of Lemma~\ref{lem:sweep}]
\emph{Number of states.}
Consider the moment before a part of size $x$ is processed, on a path that has not been rejected.
A pending demand was issued by a part of size $Q\ge x$, so $v>\eta'Q\ge\eta'x$, and $v\le x$.
The number of elements of $\G$ in $(\eta'x,x]$ is $O(\rho^{-1}\log(1/\eta))$: if $\eta'x\ge2$, then $\lceil s\rceil\in(\eta'x,x]$ forces $s\in(\eta'x/2,x]$, and otherwise the interval contains at most $2/\eta'$ integers.
Every part issues fewer than $1/\eta'$ demands and at most one reservation, so every count is at most $k/\eta'$.
The number of states is $(k/\eta')^{O(\rho^{-1}\log(1/\eta))}$, and $\rho^{-1}=O_\alpha(\eta^{-2})$ by \eqref{eq:rho}.

\emph{Number of transitions.}
The demands fulfilled by a part of size $P$ have $v>\eta'P$ by the above, so there are fewer than $1/\eta'$ of them, as for the demands it issues; each value is one of $O(\rho^{-1}\log(1/\eta))$.
The number of actions depends only on $\alpha$ and $\eta$.

\emph{$V^{\circ}$ is at least the restricted maximum.}
Let $Y$ be restricted and let every part act according to $Y$: the major part of a near cell takes action (iii) and the minor part action (ii); a part with typed cells takes action (iv), fulfilling the cells of which it is the minor part and issuing those of which it is the major part; all other parts take action (i).
A part does not have both a near cell and a typed cell, because near cells are alone in their row and column.
The margins of $Y$ give $A+D\le P$, and an issued demand has $v>\eta'M=\eta'Q$.
Between the processing of the two endpoints of a typed cell, the current size $x$ satisfies $x\ge P\ge v$, so the demand is not rejected.
The contribution of this path is $\Val(Y)$.

\emph{Reconstruction.}
Take a path that attains $V^{\circ}$.
Assign every fulfilled demand of value $v$ to an arbitrary issuer, on the other side, of a demand of that value that is still unassigned, and add $v$ to the cell of the issuer and the fulfiller.
Go through the parts in the order of the sweep, and pair every part that takes a reservation with an arbitrary issuer of the other side that was processed before it and is still unpaired; one exists because the count is non-negative.
Put $P$, the size of the part that took the reservation, in their cell; $P$ is at most the size of the issuer.
No condition on the ratio of the two sizes is needed here: any such pair gives a feasible cell.
A part that took action (iv) has row or column sum $A+D\le P$, and a part that took action (ii) or (iii) has a single cell of value at most its size.
So the result $Y^{\circ}$ is a partial table.
Several demands may land in the same cell, and by superadditivity this does not decrease the value.
Hence $\Val(Y^{\circ})\ge V^{\circ}$.
\end{proof}

\begin{proof}[Proof of Theorem~\ref{thm:ptas}]
If $\lambda=\mu$ output the matching of equal parts, of cost $0$.
Otherwise let $\tau=\eps/8$ and $\eta=\tau^{1/\bb}$, rounded down to the reciprocal of an integer.
Complete the partial table $Y^{\circ}$ of Lemma~\ref{lem:sweep} by Lemma~\ref{lem:completion}.
By Lemma~\ref{lem:sandwich} the resulting table has cost at most $K-\Val(Y^{\circ})\le S^*\le(1+\eps/2)\OPT$ when the powers are exact, and the rounding of powers adds at most $(\eps/2)\OPT$ by Section~\ref{sec:arith}.
For $\alpha\ge2$ we have $\bb=1$, $\eta=\Theta(\eps)$ and $\rho^{-1}=O(\alpha\eta^{-2})$.
\end{proof}

\subsection{Arithmetic}\label{sec:arith}

All quantities other than the powers are rational.
The powers $(1+\rho)^t$ with $t=O(\rho^{-1}\log n)$ are rationals of $\mathrm{poly}(\log n,1/\eta)$ bits, so grid values, classes and the rejection tests are computed exactly.
When $\alpha$ is not an integer, replace every contribution $v^\alpha$ or $P^\alpha$ by its value rounded down to $b$ fractional bits, written $[v^\alpha]$, and let the dynamic program maximize the rounded total.
The argument that $V^{\circ}$ is at least the restricted maximum concerns the existence of a path and is unaffected, so the rounded optimum is at least $\sum_{ij}[y_{ij}^\alpha]\ge\Val(Y)-k^22^{-b}$ for every restricted $Y$.
In the reconstruction, $\Val(Y^{\circ})$ is at least the true contribution of the path, by superadditivity of the true powers, which is at least its rounded contribution.
Hence $K-\Val(Y^{\circ})\le S^*+k^22^{-b}$.
With $b=\lceil\log_2(8k^2/(\bb\eps))\rceil$ the additive term is at most $\bb\eps/8\le(\eps/2)\OPT$ by Lemma~\ref{lem:optlower}.
The same remark applies verbatim to the algorithm of Section~\ref{sec:eptas}.

\section{An EPTAS}\label{sec:eptas}

The exponent of the sweep comes from counting pending demands value by value.
This section replaces the counts by a mixed-integer program whose number of integer variables depends only on $\alpha$ and $\eps$, and proves Theorem~\ref{thm:eptas}.

Throughout the section $\tau=\eps/18$ and $\eta=\tau^{1/\bb}$, rounded down to the reciprocal of an integer, so $\eta\le\tau\le\frac1{18}$; $\rho$, $\eta'$ and $\G$ are as in Section~\ref{sec:ptas}, and $\eta''=\eta(1-2\eta)$.
Because of the rounding, $\eta^{\bb}\le\tau$ may be strict: the statements of Section~\ref{sec:ptas} are applied with $\eta^{\bb}$ in the role of their $\tau$ and then weakened to the present $\tau=\eps/18$, which is also the $\tau$ in the definition of $N$ below.
We assume $\lambda\ne\mu$.
The plan is as follows.
Section~\ref{sec:y2} starts from an optimal table and constructs a partial table $Y_2$ of value at least $\Val(X)-9\tau\,\OPT$ with a rigid structure: the part sizes are cut into blocks of bounded ratio, typed cells stay inside blocks, and the typed cells of a part fit below the lower end of its size class.
Section~\ref{sec:milp} describes, for one block, a mixed-integer program that contains the restriction of $Y_2$ as a feasible solution and all of whose integer solutions are partial tables.
Section~\ref{sec:chain} combines the blocks.

\subsection{A structured near-optimal partial table}\label{sec:y2}

Fix an optimal table $X$.
Let $Y_0$ be the restricted partial table obtained from $X$ in the proof of Lemma~\ref{lem:sandwich}.

\paragraph{Shifted cuts.}
Let $N=\lceil6/(\bb^2\eta\tau)\rceil$ and $W=N\ln(1+\eta)$, so that $W\le6/(\bb^2\tau)+1$.
For an \emph{offset} $s\in\{0,\dots,N-1\}$ let $C_s=\{(1+\eta)^{s+jN}:j\in\mathbb Z\}$; these cut points are rational, only the $O(N\log n)$ of them between $1$ and $n$ matter, and consecutive ones have ratio $e^W$.
Consecutive cut points $p^-<p^+$ of $C_s$ delimit a \emph{block}, which consists of the parts of both sides with size in $[p^-,p^+)$.
A cell between parts of sizes $m\le M$ is \emph{cut} by $C_s$ if $m<p\le M$ for some $p\in C_s$.

The cuts are spaced finely for the following reason: a typed cell whose cost is small compared with its value has a value close to its larger endpoint, hence two endpoints that are close to each other, and it is then cut by few offsets.
Consider a typed cell of $Y_0$ that has value $x=(1-t)M$ in $X$, where $\eta\le t<1-\eta$; its endpoints satisfy $m\ge x$.
The union of all $C_s$ is $\{(1+\eta)^u:u\in\mathbb Z\}$, and at most $\ln\frac{1}{1-t}\big/\ln(1+\eta)+1$ of these points lie in $(m,M]$, each in one $C_s$.
By \eqref{eq:celllower} and \eqref{eq:elem}, $c\ge\frac12\bb\,t\,xM^\beta$, while $x^\alpha=(1-t)^\beta xM^\beta$.
We claim that
\begin{equation}\label{eq:cutcount}
\frac{(1-t)^\beta}{t}\Bigl(\frac{\ln\frac{1}{1-t}}{\ln(1+\eta)}+1\Bigr)\;\le\;\frac{3}{\bb\,\eta}.
\end{equation}
Indeed $(1-t)^\beta/t\le1/\eta$ and $1/\ln(1+\eta)\le1.2/\eta$; moreover $(1-t)^\beta\ln\frac{1}{1-t}\big/t$ is at most $2\ln2<1.4$ for $t\le\frac12$, and at most $2/(e\beta)<1.4/\bb$ for $t>\frac12$, because $u^\beta\ln(1/u)\le1/(e\beta)$ on $(0,1]$.
So the left-hand side is at most $(1.68/\bb+1)/\eta$.
Summing the contributions $x^\alpha$ of the typed cells cut by $C_s$ over all offsets $s$ therefore gives at most $\frac{2}{\bb}\cdot\frac{3}{\bb\eta}\sum_{\text{typed}}c$, and some offset $s^*$ cuts typed cells of total contribution at most
\begin{equation}\label{eq:cutloss}
\frac{6}{\bb^2\eta N}\sum_{\text{typed}}c\;\le\;\tau\sum_{\text{typed}}c .
\end{equation}
The endpoints of a near cell satisfy $\ln(M/m)\le\ln\frac1{1-\eta}<W$, so a near cell crosses at most one cut point of any $C_s$.
Let $Y_1$ be $Y_0$ without the typed cells cut by $C_{s^*}$.

\paragraph{Classes.}
The \emph{class} of a part $p$ is the integer $t$ with $(1+\rho)^t\le p<(1+\rho)^{t+1}$, and $\ell_t=\lceil(1+\rho)^t\rceil$ is its \emph{lower end}; it is an integer with $\ell_t\le p$.
A class is \emph{single-point} if the interval contains only one integer, which is then $\ell_t$, and \emph{wide} otherwise.
A wide class has $\rho(1+\rho)^t>1$, so each of its parts exceeds $1/\rho$.

\paragraph{Shrinking.}
The program of Section~\ref{sec:milp} knows the class of a part but not its size, so the typed cells of a part must fit below $\ell_t$.
For every typed cell of $Y_1$ that has an endpoint in a wide class, replace its value $\tilde x$ by
\[
x'=\max\bigl\{g\in\G:\ g\le\lfloor\tilde x/(1+\rho)\rfloor\bigr\}.
\]
Call the result $Y_2$.
Taking the lower ends to be integers is what lets single-point classes go unshrunk: there the lower end is the size of the part itself.

\begin{lemma}\label{lem:y2}
The partial table $Y_2$ has the following properties.
\begin{enumerate}
\item[(a)] Every typed cell has a value $v\in\G$ with $v>\eta''M$, where $M$ is the larger of its endpoints, and both endpoints are in the same block of $C_{s^*}$.
\item[(b)] For every part, the values of its typed cells sum to at most the lower end of its class.
\item[(c)] The near cells of $Y_2$ are those of $X$; each equals the minimum of its endpoints and is the only non-zero cell of its row and column.
\item[(d)] $\Val(Y_2)\ge\Val(X)-9\tau\,\OPT$.
\end{enumerate}
\end{lemma}

Parts (a)--(c) are verified in Appendix~\ref{app:y2}.
Part (d) is where the approximation ratio is decided, and its proof is short enough to outline here; the appendix has the details.
Compare $\Val(Y_2)$ with $\Val(X)$ cell by cell, writing $x$ and $c$ for the value and the cost of a cell in $X$.
\begin{itemize}
\item A small cell is deleted and loses $x^\alpha\le3\tau c$ by Lemma~\ref{lem:cells}(a).
\item The typed cells cut by $C_{s^*}$ lose at most $\tau\sum_{\text{typed}}c$ in total by \eqref{eq:cutloss}.
\item A typed cell that is kept and not shrunk is rounded down to the grid and loses at most $2\eta c$ by Lemma~\ref{lem:cells}(b).
\item A typed cell that is kept and shrunk has value $x'>x(1+\rho)^{-3}-1$, so $x-x'<3\rho x+1$ and, by the mean value theorem, it loses at most $3\alpha\rho\,x^\alpha+\alpha x^\beta$.
The first term is at most $6\eta c$ by Lemma~\ref{lem:cells}(b), as for the grid.
The second term comes from the additive $1$, which no relative bound controls; but a shrunk cell has an endpoint in a wide class, so $M>1/\rho$, and then $\alpha x^\beta<\alpha\rho\,\eta^{\bb-1}xM^\beta\le2\tau c$, again by Lemma~\ref{lem:cells}(b).
\item A near cell is unchanged and loses nothing.
\end{itemize}
Every cell is charged at most $8\tau$ times its own cost, plus the common charge $\tau\sum c$ for the cut, and the costs of the cells sum to $\OPT$ by \eqref{eq:cellalpha}; this gives $9\tau\,\OPT$.

\subsection{The block program}\label{sec:milp}

Fix an offset $s$ and a block with cut points $p^-<p^+$.
Let $A$ and $B$ be the sets of parts of $\lambda$ and of $\mu$ in the block; in this section the letter $B$ never denotes the metric of Section~\ref{sec:quad}.
For a lower end $\ell$, a \emph{configuration} is a multiset of elements of $\G\cap(\eta''\ell,\ell]$ with sum at most $\ell$; the empty multiset is a configuration.
Let $\mathcal K(\ell)$ be the set of configurations, and $\mathrm{mult}_\kappa(v)$ the multiplicity of $v$ in $\kappa$.
The program is given four non-negative integers, the \emph{interfaces} $r^-_{AB},r^-_{BA},r^+_{AB},r^+_{BA}$.
Here $r^-_{AB}$ is the number of near cells that cross $p^-$ with the $\lambda$-part above it, and $r^-_{BA}$ the number of those with the $\mu$-part above it; $r^+_{AB}$ and $r^+_{BA}$ are defined in the same way at $p^+$.

\paragraph{Variables.}
\begin{itemize}
\item An integer variable $y_{\sigma,t,\kappa}\ge0$ for every side $\sigma\in\{A,B\}$, every class $t$ that occurs in the block on side $\sigma$, and every $\kappa\in\mathcal K(\ell_t)$: the number of parts of that class that carry configuration $\kappa$.
\item A continuous variable $z_{ab}\in[0,1]$ for every $a\in A$ and $b\in B$: a near cell inside the block.
\item Four virtual nodes $E^-_A,E^+_A,E^-_B,E^+_B$, and continuous variables $z_{a,E^-_A},z_{a,E^+_A}\in[0,1]$ for $a\in A$ and $z_{b,E^-_B},z_{b,E^+_B}\in[0,1]$ for $b\in B$: the part is an endpoint of a near cell that crosses $p^-$ or $p^+$.
\end{itemize}
For a part $u$ let $z(u)$ denote the sum of the $z$-variables that involve $u$, and for a virtual node $E$ let $z(E)$ denote the sum of the variables that involve $E$.

\paragraph{Constraints.}
\begin{align}
&z(u)\le1&&\text{for every part }u,\label{eq:c1}\\
&\textstyle\sum_{u\in(\sigma,t)}z(u)+\sum_{\kappa}y_{\sigma,t,\kappa}=n_{\sigma,t}&&\text{for every class }(\sigma,t)\text{ with }n_{\sigma,t}\text{ parts},\label{eq:c2}\\
&z(E^-_A)=r^-_{AB},\ \ z(E^-_B)=r^-_{BA},\ \ z(E^+_B)=r^+_{AB},\ \ z(E^+_A)=r^+_{BA},&&\label{eq:c3}\\
&\textstyle\sum_{t,\kappa}y_{A,t,\kappa}\,\mathrm{mult}_\kappa(v)=\sum_{t,\kappa}y_{B,t,\kappa}\,\mathrm{mult}_\kappa(v)&&\text{for every }v\in\G\cap(\eta''\ell_{\min},p^+),\label{eq:c4}
\end{align}
where $\ell_{\min}$ is the smallest lower end of a class occurring in the block.
A value $v$ that exceeds every part of the block occurs in no configuration, so its constraint \eqref{eq:c4} is vacuous and is omitted.
Constraint \eqref{eq:c1} says that a part is an endpoint of at most one near cell; \eqref{eq:c2} says that every part of a class either is such an endpoint or receives exactly one configuration; \eqref{eq:c3} fixes the numbers of near cells that leave the block in each direction; and \eqref{eq:c4} says that every typed value is carried equally often on the two sides, so that the carriers can be matched into cells.
In \eqref{eq:c3}, a near cell crossing $p^-$ with its $\lambda$-part above has that part in this block, and one crossing $p^+$ with its $\lambda$-part above has its $\mu$-part in this block.

\paragraph{Objective.}
Maximize
\begin{equation}\label{eq:obj}
\sum_{a,b}\min(a,b)^\alpha z_{ab}+\sum_{a\in A}a^\alpha z_{a,E^+_A}+\sum_{b\in B}b^\alpha z_{b,E^+_B}+\sum_{t,\kappa}y_{A,t,\kappa}\sum_{v\in\kappa}v^\alpha .
\end{equation}
A near cell that crosses $p^+$ is accounted for in the block below $p^+$, at the value of its lower endpoint, and typed cells are counted on side $A$ only.

\begin{lemma}[total unimodularity]\label{lem:tu}
For fixed $y$, the matrix of the constraints \eqref{eq:c1}--\eqref{eq:c3} and $0\le z\le1$ in the variables $z$ is totally unimodular.
Consequently, for integer $y$ and integer interfaces, if the program in $z$ is feasible then it has an optimal solution with $z\in\{0,1\}$.
\end{lemma}
\begin{proof}
Let $H$ be the graph whose vertices are the parts and the four virtual nodes and whose edges are the $z$-variables.
It is bipartite with sides $A\cup\{E^-_B,E^+_B\}$ and $B\cup\{E^-_A,E^+_A\}$.
Every constraint is the sum of the edges incident to a vertex set $S$ lying on one side: a single part, a class, or a single virtual node.
On each side these sets form a laminar family.
We verify the criterion of Ghouila-Houri \cite{ghouilahouri1962caracterisation}, see \cite[Theorem~19.3]{schrijver1986theory}: every set $R$ of rows can be signed so that the signed sum of the rows has entries in $\{-1,0,1\}$.
On each side, order the sets of $R$ by inclusion; when a class has a single part the sets of \eqref{eq:c1} and \eqref{eq:c2} coincide, and we put that of \eqref{eq:c1} below.
The \emph{depth} $d$ of a set is the number of sets of $R$ strictly above it.
Give a set on the first side the sign $(-1)^d$ and a set on the second side the sign $-(-1)^d$.
For an edge, the sets of $R$ containing its endpoint on the first side form a chain with depths $0,1,2,\dots$, so their signs sum to $0$ or $1$; on the second side they sum to $0$ or $-1$.
The total is in $\{-1,0,1\}$.
Adding unit rows for the bounds and turning inequalities into equations preserves total unimodularity.
\end{proof}

\begin{lemma}[soundness]\label{lem:sound}
Let $(y,z)$ be feasible with $y$ integer and $z\in\{0,1\}$.
Then there is a partial table $Y$ supported on $A\times B$ such that the parts $u$ with $z_{u,E}=1$ for a virtual node $E$ have no cell in $Y$, and such that $\Val(Y)$ plus the second and third sums of \eqref{eq:obj} is at least the objective value.
\end{lemma}
\begin{proof}
By \eqref{eq:c1} and \eqref{eq:c2}, in each class exactly $n_{\sigma,t}-\sum_\kappa y_{\sigma,t,\kappa}$ parts have $z(u)=1$.
Distribute configurations to the remaining parts of the class according to $y$; a part \emph{carries} the values of its configuration.
By \eqref{eq:c4} every value $v$ is carried equally often on the two sides.
Match the carriers of $v$ on side $A$ with those on side $B$ arbitrarily and add $v$ to the cell of each matched pair.
For every $z_{ab}=1$ put $\min(a,b)$ in cell $(a,b)$.
A part has either one near cell of value at most its size, or one edge to a virtual node and no cell, or a configuration of sum at most $\ell_t$, which is at most its size.
Values added to the same cell are merged, which by superadditivity does not decrease the value.
\end{proof}

\begin{lemma}[inclusion]\label{lem:incl}
For the offset $s^*$, restrict $Y_2$ to the block and let the interfaces be the numbers of near cells of $Y_2$ that cross $p^-$ and $p^+$ in each direction.
This defines a feasible solution with $y$ integer and $z\in\{0,1\}$ whose objective value is the value of the cells of $Y_2$ inside the block plus that of the near cells of $Y_2$ that cross $p^+$.
\end{lemma}
\begin{proof}
Set $z_{ab}=1$ for the near cells inside the block.
A near cell crosses at most one cut point; connect each of its endpoints to the corresponding virtual node of its own block.
By Lemma~\ref{lem:y2}(a,b) the multiset of typed values of a part of class $t$ is in $\mathcal K(\ell_t)$, since $v>\eta''M\ge\eta''\ell_t$; a part without cells receives the empty configuration.
By Lemma~\ref{lem:y2}(c) an endpoint of a near cell carries nothing, so \eqref{eq:c1} and \eqref{eq:c2} hold, and \eqref{eq:c3} holds by the choice of the interfaces.
Both endpoints of a typed cell are in the block and each carries its value once, which gives \eqref{eq:c4}; the value is in the stated range because $\eta''\ell_{\min}<v$ and $v$ is at most a part of the block.
The value of a near cell crossing $p^+$ is the $\alpha$-th power of its endpoint below $p^+$, which is in this block.
\end{proof}

\subsection{Chaining the blocks}\label{sec:chain}

Fix an offset $s$ and let $B_1,\dots,B_T$ be the non-empty blocks in increasing order of size; $T\le k$.
An interface between consecutive non-empty blocks is a pair $r=(r_{AB},r_{BA})\in\{0,\dots,k\}^2$.
Let $\Phi_t(r^-,r^+)$ be the optimum of the program of block $B_t$ with these interfaces, or $-\infty$ if it is infeasible.
Define
\[
F_1(r)=\Phi_1\bigl((0,0),r\bigr),\qquad F_t(r)=\max_{r'}\bigl[F_{t-1}(r')+\Phi_t(r',r)\bigr],
\]
and let $F^{(s)}=F_T(0,0)$.

\paragraph{Reconstruction.}
Retrace the maximizing interfaces and apply Lemma~\ref{lem:sound} in every block.
At the cut between $B_{t}$ and $B_{t+1}$, the parts joined to $E^-_A$ in $B_{t+1}$ are $\lambda$-parts and those joined to $E^+_B$ in $B_t$ are $\mu$-parts, and by \eqref{eq:c3} there are equally many of each.
Match them arbitrarily and put $\min(a,b)=b$ in the cell of each pair; do the same in the other direction.
Whatever the matching, the cell has the value of its endpoint below the cut, which is the value recorded in \eqref{eq:obj}.
The matched parts have no other cell.
The result $Y^{(s)}$ is a partial table with $\Val(Y^{(s)})\ge F^{(s)}$.

When two consecutive non-empty blocks are separated by empty blocks, the reconstruction is unchanged, and the near cells of $Y_2$ contribute nothing to such an interface because they cross at most one cut point.

\begin{proof}[Proof of Theorem~\ref{thm:eptas}]
The algorithm computes $F^{(s)}$ for every offset $s$, takes the offset with the largest $F^{(s)}$, reconstructs $Y^{(s)}$ and completes it by Lemma~\ref{lem:completion}.

\emph{Correctness.}
For the offset $s^*$, the interfaces of $Y_2$ are admissible, and by Lemma~\ref{lem:incl} every cell of $Y_2$ is counted in exactly one block.
Hence $\max_sF^{(s)}\ge F^{(s^*)}\ge\Val(Y_2)$, and the output has cost at most
\[
K-\Val(Y_2)\;\le\;\OPT+9\tau\,\OPT=(1+\eps/2)\OPT
\]
by Lemma~\ref{lem:y2}(d).
The rounding of powers costs another $(\eps/2)\OPT$ as in Section~\ref{sec:arith}; the values $F^{(s)}$ that the algorithm compares are then rationals.

\emph{Running time.}
A block spans a ratio $e^W$, so at most $W/\ln(1+\rho)+2=O_\alpha(\tau^{-1}\eta^{-2})$ classes occur in it.
A configuration has at most $1/\eta''$ elements, each one of $O(\rho^{-1}\log(1/\eta))$ values, so $|\mathcal K(\ell)|=2^{O_\alpha(\eta^{-1}\log(1/\eta))}$ and the block program has $d=2^{O_\alpha(\eta^{-1}\log(1/\eta))}$ integer variables, at most $k^2+2k$ continuous variables and polynomially many constraints.
By Lemma~\ref{lem:sparse} below it has an optimal solution in which at most $s_0=\tilde O_\alpha(\tau^{-1}\eta^{-2})$ integer variables are non-zero.
We enumerate the at most $(d+1)^{s_0}=2^{\tilde O_\alpha(\tau^{-1}\eta^{-3})}$ candidate supports and, for each, solve the program restricted to these integer variables.
A mixed-integer program with a fixed number $s_0$ of integer variables is solvable in polynomial time \cite[Section~5]{lenstra1983integer}, and in time $s_0^{O(s_0)}$ times a polynomial in its size \cite[Section~5]{kannan1987minkowski}.
These algorithms decide feasibility; we find the optimum by binary search on the objective, fix the integer part $y$ that is returned, and re-solve the linear program in $z$ without the threshold constraint, which has a $0/1$ optimal vertex by Lemma~\ref{lem:tu}.
There are $N$ offsets, at most $k$ non-empty blocks for each, and $(k+1)^4$ interface tuples per block.
The total time is $2^{\tilde O_\alpha(\tau^{-1}\eta^{-3})}\cdot L^{O(1)}$, and $\tau^{-1}\eta^{-3}=O((18/\eps)^{1+3/\bb})$.
\end{proof}

\begin{lemma}[sparse optimal solutions]\label{lem:sparse}
Let $A\in\mathbb Z^{m\times d}$ have entries of absolute value at most $\Delta$, and suppose that no non-zero $u\in\mathbb Z^d_{\ge0}$ satisfies $Au=0$.
Let $c\in\mathbb R^d$ and $y^*\in\mathbb Z^d_{\ge0}$.
Then there is $y\in\mathbb Z^d_{\ge0}$ with $Ay=Ay^*$, $c\cdot y\ge c\cdot y^*$ and at most $4m\log_2(4m\Delta)$ non-zero entries.
\end{lemma}
\begin{proof}
This is the argument of \cite{eisenbrand2006caratheodory} with an objective added.
Among the vectors $y\in\mathbb Z^d_{\ge0}$ with $Ay=Ay^*$ and $c\cdot y\ge c\cdot y^*$ choose one whose support $S$ is smallest, and let $s=|S|$.
The vectors $A\mathbf 1_T$, $T\subseteq S$, lie in $\{-s\Delta,\dots,s\Delta\}^m$.
If $2^s>(2s\Delta+1)^m$, two distinct subsets $T_1,T_2$ give the same vector, and $u=\mathbf 1_{T_1\setminus T_2}-\mathbf 1_{T_2\setminus T_1}$ is a non-zero vector in $\{-1,0,1\}^d$ supported in $S$ with $Au=0$.
By assumption neither $u$ nor $-u$ is non-negative, so $u$ has entries of both signs; replacing $u$ by $-u$ if necessary, $c\cdot u\ge0$.
Let $t\ge1$ be the largest integer with $y+tu\ge0$.
Then $y+tu$ satisfies the same two conditions and has smaller support, a contradiction.
Hence $s\le m\log_2(2s\Delta+1)$, which fails for $s>4m\log_2(4m\Delta)$.
\end{proof}

In the block program, let $A$ be the matrix of the coefficients of $y$ in \eqref{eq:c2} and \eqref{eq:c4}.
It has $m=O_\alpha(\tau^{-1}\eta^{-2})$ rows, one for each class and one for each grid value in an interval of ratio at most $(1+\rho)e^W/\eta''$, where $\ln(1/\eta'')=O_\alpha(1/\tau)$, and entries of absolute value at most $1/\eta''$, and every variable $y_{\sigma,t,\kappa}$ has coefficient $1$ in the row \eqref{eq:c2} of its class and coefficient $0$ in the other rows \eqref{eq:c2}, so $Au=0$ has no non-zero non-negative solution.
Given an optimal solution $(y^*,z^*)$, replacing $y^*$ by the vector $y$ of Lemma~\ref{lem:sparse} for the objective coefficients of \eqref{eq:obj} leaves \eqref{eq:c2} and \eqref{eq:c4} satisfied, does not affect \eqref{eq:c1} and \eqref{eq:c3}, and does not decrease the objective.
So an optimal solution with at most $s_0=4m\log_2(4m/\eta'')$ non-zero integer variables exists, as used in the proof of Theorem~\ref{thm:eptas}.

\paragraph{Comparison with the scheme for uniform machines.}
The architecture above, configurations for the aggregated part and a fixed-dimension mixed-integer program, is that of \cite{jansen2010eptas}.
Three points differ.
First, the continuous variables of Jansen's program are rounded with an additive loss that the makespan absorbs, whereas ours describe near cells, whose cost may be zero, and must be rounded without loss; this is the role of Lemma~\ref{lem:tu}.
Second, our objective is not a bottleneck: errors are charged cell by cell through \eqref{eq:cellalpha}, and the shrinking step exists only to make this charging compatible with classes.
Third, the scales are decoupled by shifting, at the price of an interface of two integers per cut, instead of by a single program over all scales.
The use of a support bound to reach single-exponential time follows \cite{jansen2010eptas}; see \cite{jansen2020closing} for a sharper use of it.
The scheme of \cite{wang2026approximation} for the maximum is organized differently, around a configuration linear program and slot rounding, and it handles any number of marginals; we do not know whether its rounding can be made lossless on near cells.

\section{Hardness}\label{sec:hardness}

All lower bounds come from one observation.
By strict superadditivity, a column $j$ of a table satisfies $\sum_ix_{ij}^\alpha\le\mu_j^\alpha$, with equality if and only if the column has a single non-zero cell.
Hence
\begin{equation}\label{eq:packing}
\max_{X\in T(\lambda,\mu)}\Val(X)\le\sum_j\mu_j^\alpha ,
\end{equation}
with equality if and only if the parts of $\mu$ can be packed into bins of sizes $\lambda$ so that every bin is filled exactly.

\begin{theorem}\label{thm:hard}
Fix $\alpha>1$.
\begin{enumerate}
\item[(i)] Deciding whether $\qs_\alpha(\lambda,\mu)\le\frac12\bigl(\sum_i\lambda_i^\alpha-\sum_j\mu_j^\alpha\bigr)$ is NP-hard on instances whose parts are bounded by a polynomial in the number of parts, already when all parts of $\lambda$ are equal.
\item[(ii)] For $\alpha=2$, deciding whether $\qs(\lambda,\mu)\le Q$ is strongly NP-complete.
\item[(iii)] Unless $\mathrm P=\mathrm{NP}$, there is no algorithm that outputs a table of cost at most $(1+\eps)\,\qs_\alpha$ in time polynomial in $L$ and $1/\eps$.
\end{enumerate}
\end{theorem}
\begin{proof}
(i) We reduce from 3-Partition: given integers $a_1,\dots,a_{3m}$ with $\sum_ja_j=mC$ and $C/4<a_j<C/2$, decide whether they split into $m$ groups of sum $C$.
The problem is NP-hard even when the $a_j$ are bounded by a polynomial in $m$ \cite[SP15]{garey1979computers}.
Let $\lambda=(C^m)$ and $\mu=(a_1,\dots,a_{3m})$.
By \eqref{eq:packing}, $\qs_\alpha(\lambda,\mu)=K_0:=\frac12(mC^\alpha-\sum_ja_j^\alpha)$ if the instance has a solution and $\qs_\alpha(\lambda,\mu)>K_0$ otherwise.
For the maximization form and all R\'enyi orders this is the reduction of \cite{kovacevic2015entropy}.

(ii) For $\alpha=2$ the cost of a table is an integer computable in polynomial time, and a table with $k(\lambda)k(\mu)$ entries of $O(\log n)$ bits is a certificate.

(iii) Consider the instances of (i).
If there is no solution, every table has a column $a\ge2$ with at least two non-zero cells, whose contribution is at most $(a-1)^\alpha+1\le a^\alpha-g_\alpha$ with $g_\alpha=2^\alpha-2>0$, because $a\mapsto a^\alpha-(a-1)^\alpha$ is increasing.
So $\qs_\alpha\ge K_0+g_\alpha$ in that case, while $K_0\le n^\alpha$.
Run the algorithm with $\eps=g_\alpha/(2n^\alpha)$.
If the instance has a solution, the output has cost less than $K_0+g_\alpha$ and therefore no column with two non-zero cells; if not, every table has such a column.
Inspecting the output thus decides 3-Partition, with no comparison of irrational numbers, and $1/\eps$ is polynomial in $L$ on instances with polynomially bounded numbers.
\end{proof}

For non-integer $\alpha$ we do not claim membership in NP, since comparing a sum of irrational powers with a threshold is not known to be possible in polynomial time.

\paragraph{Number of parts as a parameter.}
Let $k(\lambda)$ be the number of parts of $\lambda$.
Under binary encoding the problem is NP-hard already for $k(\lambda)=2$: for $\lambda=(C,C)$, \eqref{eq:packing} is the Partition problem.
Under unary encoding a dynamic program over the residual capacities of the rows runs in time $L^{O(k(\lambda))}$, and this cannot be improved to fixed-parameter tractability.

\begin{corollary}\label{cor:w1}
Fix $\alpha>1$.
Under unary encoding, computing $\qs_\alpha(\lambda,\mu)$ is $\mathrm W[1]$-hard parameterized by $k(\lambda)$, already when all parts of $\lambda$ are equal, and under ETH it has no algorithm with running time $f(k(\lambda))\cdot L^{o(k(\lambda)/\log k(\lambda))}$.
\end{corollary}
\begin{proof}
Unary Bin Packing parameterized by the number of bins has these lower bounds \cite[Theorems~2 and~3]{jansen2013bin}, and we may assume that the total item size equals the total capacity by adding items of size $1$, which does not change the answer.
By \eqref{eq:packing} such an instance with $\varkappa$ bins of capacity $C$ and items $a_1,\dots,a_t$ is a yes-instance if and only if $\max_X\Val(X)=\sum_ja_j^\alpha$ for $\lambda=(C^\varkappa)$ and $\mu=(a_1,\dots,a_t)$; by the gap $g_\alpha$ of the previous proof it suffices to compute $\qs_\alpha$ to within $g_\alpha/2$.
\end{proof}

\paragraph{The dependence on $\eps$.}
We use the reduction of Chen, Jansen and Zhang \cite{chen2018optimality} from a restricted satisfiability problem, called 3SAT$'$ there, to scheduling on identical machines.
For every fixed $\delta_0$ such that $1/\delta_0\ge2$ is an integer it maps, in polynomial time, a 3SAT$'$ formula with $\nu$ variables to $m=O(\nu)$ machines and $O(\nu)$ jobs with integer processing times $a_1,\dots,a_l$ such that, for an integer $T$ with $\nu^{1+\delta_0}\le T\le C\nu^{1+\delta_0}$ and $C$ depending only on $\delta_0$: every $a_j$ is at least $T/10^5$ and at most $(1-4\cdot10^{-5})T$; $\sum_ja_j=mT$; and the formula is satisfiable if and only if the jobs can be scheduled with makespan at most $T$, that is, with every machine loaded exactly $T$.
The bounds on the $a_j$ and their sum are read off the list of processing times in the construction \cite[Section~2.2.2]{chen2018optimality}.
Under ETH, 3SAT$'$ cannot be decided in time $2^{o(\nu)}$ \cite[Corollary~7]{chen2018optimality}.

\begin{proposition}\label{prop:eth}
Fix $\alpha>1$.
Under ETH, for every $\delta>0$ there is no algorithm that computes a table of cost at most $(1+\eps)\qs_\alpha(\lambda,\mu)$ in time $2^{O((1/\eps)^{1/2-\delta})}L^{O(1)}$, even when all parts of $\lambda$ are equal.
\end{proposition}
\begin{proof}
We may assume that $\delta\le1/4$ and that $1/(2\delta)$ is an integer, since the statement for a smaller $\delta$ implies it for a larger one; apply the reduction with $\delta_0=2\delta$ and let $\lambda=(T^m)$ and $\mu=(a_1,\dots,a_l)$.
Call a table \emph{perfect} if every column has a single non-zero cell; perfect tables correspond to schedules in which every machine has load $T$.
A perfect table has value $V_0=\sum_ja_j^\alpha$ and cost $K_0=\frac{1}{2}(mT^\alpha-V_0)\le\frac{1}{2}mT^\alpha$.
In a table that is not perfect some column $j$ has at least two non-zero cells, and by convexity their contributions sum to at most $(a_j-1)^\alpha+1\le a_j^\alpha-\alpha(a_j-1)^{\alpha-1}+1$; the other columns contribute at most $a_{j'}^\alpha$ each.
So every table that is not perfect has cost at least $K_0+\gamma$ with $\gamma=\alpha(T/10^5-1)^{\alpha-1}-1$, and $\gamma\ge(T/10^6)^{\alpha-1}$ once $\nu$, and hence $T\ge\nu$, exceeds a constant that depends on $\alpha$.
Let $1/\eps=\lceil10^{6(\alpha-1)}\rceil mT$, so that $\eps\cdot\frac{1}{2}mT^\alpha<\gamma$.
If the formula is satisfiable, then $\qs_\alpha=K_0$ and every table of cost at most $(1+\eps)K_0<K_0+\gamma$ is perfect; if it is not, no table is perfect.
Hence the formula is satisfiable if and only if the table returned by the algorithm is perfect, which is checked by inspection.
Since $1/\eps=O(\nu^{2+2\delta})$ and $(2+2\delta)(\frac{1}{2}-\delta)<1-\delta$, the running time would be $2^{O(\nu^{1-\delta})}\nu^{O(1)}=2^{o(\nu)}$.
\end{proof}

So a running time of the form $2^{\mathrm{poly}(1/\eps)}L^{O(1)}$, as in Theorem~\ref{thm:eptas}, cannot be improved to one that is subexponential in $(1/\eps)^{1/2}$; the powers $1/2$ and $4$ are far apart, and we do not know the right one.
A reduction in the concurrent manuscript \cite{wang2026approximation}, which we have not verified, would raise the excluded power from $1/2$ to $1$ by the same argument.
The power $1/2$ is also what is excluded under ETH for approximation schemes minimizing the $\ell_q$-norm of machine loads \cite{chen2022tight}, a convex objective on the same packings.

\paragraph{Where the lower bounds live.}
Let $V^*=\max_X\Val(X)$.
On the instances of Theorem~\ref{thm:hard} and on those of Proposition~\ref{prop:eth}, where every part of $\mu$ is smaller than the parts of $\lambda$ by a constant factor, $\qs_\alpha=\Theta_\alpha(V^*)$, a regime in which a $(1-\eps)$-approximation of $V^*$ is already a $(1+O_\alpha(\eps))$-approximation of $\qs_\alpha$.
The lower bounds are not confined to that regime, nor to instances in which $\lambda$ and $\mu$ share parts.

\begin{lemma}[lifting]\label{lem:lift}
Let $a_1,\dots,a_l$ be positive integers with $\sum_ja_j=mC$, and let $A>C$ be an integer with $A^\alpha-(A-1)^\alpha-1>(mC)^\alpha$.
Let $\lambda=((A+C)^m)$ and $\mu=(A^m,a_1,\dots,a_l)$.
Then
\[
\qs_\alpha(\lambda,\mu)=\frac m2\bigl((A+C)^\alpha-A^\alpha-C^\alpha\bigr)+\qs_\alpha\bigl((C^m),(a_1,\dots,a_l)\bigr),
\]
and a table for $(\lambda,\mu)$ is optimal if and only if every column of size $A$ has a single non-zero cell and the remaining columns form an optimal table for $((C^m),(a_1,\dots,a_l))$.
The condition on $A$ holds for $A=(mC+2)^p$ with any integer $p\ge\alpha/(\alpha-1)$.
\end{lemma}
\begin{proof}
Let $V'$ be the maximum of $\Val$ over $T((C^m),(a_1,\dots,a_l))$.
Let $X\in T(\lambda,\mu)$.
Suppose first that every column of size $A$ has a single non-zero cell.
Two such cells cannot lie in the same row because $2A>A+C$, so every row contains exactly one of them, and what remains of the rows has size $C$.
The remaining columns then form a table in $T((C^m),(a_1,\dots,a_l))$, so $\Val(X)\le mA^\alpha+V'$, with equality if and only if that table is optimal.
Suppose now that some column of size $A$ has at least two non-zero cells.
By convexity it contributes at most $(A-1)^\alpha+1$; the other columns of size $A$ contribute at most $A^\alpha$ each, and the columns $a_j$ at most $\sum_ja_j^\alpha\le(mC)^\alpha$ in total.
Hence $\Val(X)\le mA^\alpha-\bigl(A^\alpha-(A-1)^\alpha-1\bigr)+(mC)^\alpha<mA^\alpha\le mA^\alpha+V'$.
So the maximum of $\Val$ over $T(\lambda,\mu)$ is $mA^\alpha+V'$, attained exactly as stated, and the formula follows by subtracting from $K=\frac12\bigl(m(A+C)^\alpha+mA^\alpha+\sum_ja_j^\alpha\bigr)$.
For the last claim, $A^\alpha-(A-1)^\alpha\ge\alpha(A-1)^{\alpha-1}>(A-1)^{\alpha-1}$ and $(A-1)^{\alpha-1}\ge(mC+1)^{\alpha}>(mC)^\alpha+1$ for $A=(mC+2)^p$, since $A-1\ge(mC+1)^p$.
\end{proof}

\begin{proposition}\label{prop:smallcost}
Fix $\alpha>1$ and $c\in(0,1)$.
Theorem~\ref{thm:hard}(i) and~(iii) remain true when restricted to instances in which $\lambda$ and $\mu$ have no part in common, all parts of $\lambda$ are equal, and $\qs_\alpha(\lambda,\mu)\le n^{-c}\,V^*$.
On such instances there is, under ETH, a constant $\kappa=\kappa(\alpha,c)>0$ such that no algorithm computes a table of cost at most $(1+\eps)\qs_\alpha$ in time $2^{O((1/\eps)^{\kappa})}L^{O(1)}$.
\end{proposition}
\begin{proof}
Start from an instance $((C^m),(a_1,\dots,a_l))$ of Theorem~\ref{thm:hard} or of Proposition~\ref{prop:eth}; in both, $mC$ is polynomially bounded and, assuming $C\ge8$ as we may, $2\le a_j<C$ for all $j$. (In Proposition~\ref{prop:eth} the capacity is called $T$; we write $C$ for it here.)
Let $(\lambda,\mu)$ be the instance of Lemma~\ref{lem:lift} with $A=(mC+2)^p$, for an integer $p\ge\alpha/(\alpha-1)$ chosen below.
No $a_j$ equals $A$ or $A+C$, so $\lambda$ and $\mu$ have no common part, and the numbers remain polynomially bounded.

\emph{Small cost.}
The explicit term of the lemma is at most $\frac m2\alpha C(A+C)^{\alpha-1}\le\alpha2^{\alpha-2}mCA^{\alpha-1}$, and the old cost is at most $(mC)^\alpha<A^{\alpha-1}$, so $\qs_\alpha(\lambda,\mu)\le\alpha2^{\alpha-1}mCA^{\alpha-1}$, while $V^*\ge mA^\alpha$.
Hence $\qs_\alpha/V^*\le\alpha2^{\alpha-1}C/A\le\alpha2^{\alpha-1}A^{-1+1/p}$, and $n=m(A+C)\le A^{1+1/p}$; this gives $\qs_\alpha\le n^{-c}V^*$ once $p$ is large enough in terms of $\alpha$ and $c$.

\emph{Hardness.}
By the lemma, the old instance has a table in which every column has a single non-zero cell if and only if $\qs_\alpha(\lambda,\mu)=\frac m2((A+C)^\alpha-A^\alpha-C^\alpha)+K_0$, which is (i).
Let $V'$ be as in the proof of the lemma; since some table has a cell equal to $a_1$, $V'\ge a_1^\alpha$.
By that proof, a table for $(\lambda,\mu)$ whose cost exceeds the optimum by less than $V'$ has a single non-zero cell in every column of size $A$, and its remaining columns form a table for the old instance whose cost exceeds the old optimum by the same amount.
The gaps used in the proofs of Theorem~\ref{thm:hard}(iii) and of Proposition~\ref{prop:eth}, namely $g_\alpha<2^\alpha\le a_1^\alpha$ and $\gamma<\alpha C^{\alpha-1}\le a_1^\alpha$ (the latter for $C$ large, as $a_1\ge C/10^5$), are smaller than $V'$.
So both arguments go through with the optimum $\qs_\alpha(\lambda,\mu)$ in place of $K_0$: the returned table is inspected in the columns $a_j$.
The only change is the value of $1/\eps$, which is multiplied by at most $\qs_\alpha(\lambda,\mu)/K_0$, a polynomial in the size of the instance whose degree depends on $\alpha$ and $p$.
This preserves (iii).
In Proposition~\ref{prop:eth}, $1/\eps$ becomes $O(\nu^{D})$ for a constant $D$ depending on $\alpha$, $p$ and $\delta_0$, and every $\kappa<1/D$ is excluded.
\end{proof}

In these instances $V^*/\qs_\alpha\ge n^{c}$, so an approximation of the maximum $V^*$ within $1\pm\delta$ gives a guarantee for $\qs_\alpha$ only when $1/\delta\ge n^{c}$.
They have a special form, however: the cells of value $A$ are forced, and the hard choice concerns only what is left of the rows.
(These cells are near cells in the sense of Section~\ref{sec:ptas} when $\eta\ge C/(A+C)$, and typed cells for the smaller values of $\eta$ that the reductions use.)
We do not know a family of hard instances in which the choice of the cells that nearly fill their row and column is itself the difficulty; this is the part of the problem that the flow of Section~\ref{sec:milp} solves exactly.

\paragraph{The opposite direction is easy.}
Minimizing $\Val(X)$ over $T(\lambda,\mu)$, which corresponds to the largest disagreement between two clusterings with the given sizes, is a minimum-cost flow problem with separable convex costs and is solvable in time polynomial in $L$ \cite{minoux1986solving}.
The transportation polytope is the same; the direction of the optimization decides the complexity.

\section{The geometry of the profile distance}\label{sec:geom}

This section concerns $\alpha=2$ and the metric space $\K_n$ of the partitions of $n$ with the distance $\qs$.
For a metric space $\mathcal X$, $c_p(\mathcal X)$ denotes the least distortion of an embedding of $\mathcal X$ into $\ell_p$.

Let $R=\lfloor\sqrt n\rfloor$, $T=\lfloor n/(R+1)\rfloor$ and $N_\lambda(s)=|\{i:\lambda_i>s\}|$.
The \emph{hook map} is
\[
\Psi_n(\lambda)=\Bigl(g(\lambda_1),\dots,g(\lambda_R);\ 1\cdot\bigl(N_\lambda(1)-R\bigr)^+,\ \dots,\ (T-1)\cdot\bigl(N_\lambda(T-1)-R\bigr)^+\Bigr)\in\mathbb Z^{d},
\]
where $d=R+T-1<2\sqrt n$.
It records the first $R$ parts by their energies and the remaining parts, all of which are smaller than $\sqrt n$, by weighted column counts of the Ferrers diagram.

\begin{theorem}\label{thm:hook}
For all $\lambda,\mu\vdash n$, $\|\Psi_n(\lambda)-\Psi_n(\mu)\|_1=B(\lambda,\mu)$.
Consequently $\Psi_n$ embeds $\K_n$ into $\ell_1^d$ with distortion less than $2$ and into $\ell_2^d$ with distortion less than $2\sqrt d<2\sqrt2\,n^{1/4}$.
\end{theorem}
\begin{proof}
Split $B$ into the terms with $i\le R$, which are the first $R$ coordinates, and those with $i>R$.
Write $g(x)=\sum_{s\ge1}s\,\mathbf 1[x>s]$.
For a fixed $i$ the differences $\mathbf 1[\lambda_i>s]-\mathbf 1[\mu_i>s]$ have the same sign for all $s$, so
\[
\sum_{i>R}\bigl|g(\lambda_i)-g(\mu_i)\bigr|=\sum_{s\ge1}s\sum_{i>R}\bigl|\mathbf 1[\lambda_i>s]-\mathbf 1[\mu_i>s]\bigr|=\sum_{s\ge1}s\,\bigl|(N_\lambda(s)-R)^+-(N_\mu(s)-R)^+\bigr| ,
\]
the last step because $\{i>R:\lambda_i>s\}=\{R+1,\dots,N_\lambda(s)\}$ is an interval.
If $N_\lambda(s)\ge R+1$ then $(R+1)(s+1)\le n$, so $s\le T-1$ and the terms with $s\ge T$ vanish.
The distortion bounds follow from Theorem~\ref{thm:sandwich} and $\|v\|_2\le\|v\|_1\le\sqrt d\,\|v\|_2$.
\end{proof}

\begin{theorem}\label{thm:c2lower}
Let $n\ge16$ and $D=\lfloor\lfloor\sqrt n\rfloor/2\rfloor$.
Every map from $\K_n$ to a Hilbert space has distortion at least $\sqrt D/4$.
Hence $c_2(\K_n)=\Theta(n^{1/4})$.
\end{theorem}
\begin{proof}
Let $A_i=2D+2i$ for $1\le i\le D$ and $F=n-\sum_iA_i\ge D$.
For $x\in\{0,1\}^D$ let $\lambda(x)$ have the parts $A_i+x_i$ and $F-|x|$ parts equal to $1$.
The parts $A_i+x_i$ lie in disjoint intervals in the same order for every $x$, and $g(1)=g(0)=0$, so $B(\lambda(x),\lambda(y))=\sum_{i:x_i\ne y_i}A_i$, which is between $(2D+2)h$ and $4Dh$ for Hamming distance $h$.
By Theorem~\ref{thm:sandwich}, $(D+1)h\le\qs(\lambda(x),\lambda(y))\le4Dh$.
Let $f$ map $\K_n$ to a Hilbert space with $a\,\qs\le\|f(\lambda)-f(\mu)\|\le b\,\qs$, and write $f(x)$ for $f(\lambda(x))$.
The $2^{D-1}$ antipodal pairs of the cube have $h=D$ and the $D2^{D-1}$ edges have $h=1$, so Enflo's inequality \cite{enflo1970nonexistence} (Lemma~\ref{lem:enflo} in Appendix~\ref{app:quad}) gives $2^{D-1}a^2(D+1)^2D^2\le D2^{D-1}b^2(4D)^2$.
Hence $b/a\ge(D+1)/(4\sqrt D)>\sqrt D/4$.
\end{proof}

\begin{proposition}\label{prop:c1}
$c_1(\K_3)=c_1(\K_4)=1$, $c_1(\K_5)=c_1(\K_6)=15/13$ and $c_1(\K_7)=50/43$.
Consequently $50/43\le c_1(\K_n)<2$ for every $n\ge7$, and $\qs$ is not of negative type for $n\ge5$.
\end{proposition}

The values are optima of linear programs over the cut cone, certified by exact rational primal and dual solutions (Appendix~\ref{app:quad}).
Monotonicity in $n$ follows from Lemma~\ref{lem:kernel}: adding a part $1$ to every partition embeds $\K_n$ isometrically into $\K_{n+1}$.
So the factor $2$ lost by $B$ is not entirely an artifact, but its true value is open.

\paragraph{Formal verification.}
Proposition~\ref{prop:graph} (the equivalence of the two definitions of $\qs$ and the metric axioms), Theorem~\ref{thm:sandwich} (the two inequalities and the tightness of the constant $2$), and Theorems~\ref{thm:hook} and~\ref{thm:c2lower}, including Enflo's inequality for the cube, are formalized in Lean~4 with Mathlib, with the constants stated above and with no axioms beyond the three standard ones.
The formal statement of the main result quantifies over all maps into real inner product spaces and uses the graph-theoretic definition of $\qs$ from Proposition~\ref{prop:graph}.
The approximation schemes, the hardness results, the exact algorithms and Proposition~\ref{prop:c1} are not formalized.
The development is available at \url{https://github.com/JayLiu7319/ClusterGraphLean} (commit \texttt{f9f28fb}).

\section{Open problems}\label{sec:open}

\paragraph{Shannon entropy.}
As $\alpha\to1$ the normalized cost tends to the variation of information $2H(U,V)-H(U)-H(V)$, minimized over couplings with given marginals.
Our running time degrades in this limit, and the obstacle is structural rather than a matter of constants.
The cell decomposition and the exchange lemma survive, with $c_{ij}=x\log(\lambda_i/x)+x\log(\mu_j/x)$.
But a small cell now has value $x\log x$ and cost about $x\log(M/x)$, and their ratio grows with the scale, so small cells can no longer be deleted and recovered by an arbitrary completion.
A scheme would have to optimize the completion together with the structured part.
Whether the minimum variation of information between two clusterings with prescribed sizes admits a PTAS is open.

\paragraph{The dependence on $\eps$.}
The exponent of Theorem~\ref{thm:eptas} is $\tilde O_\alpha(\eps^{-4})$ for $\alpha\ge2$, while Proposition~\ref{prop:eth} excludes $(1/\eps)^{1/2-\delta}$.
The grid ratio $1+\Theta(\eps^2)$ is forced in our analysis by typed cells whose value is within a factor $1-\eps$ of their larger endpoint, and whose cost is therefore only an $\eps$ fraction of their value.
Such cells are close to near cells, and treating them exactly, as near cells are treated, may allow a coarser grid and a lower exponent.
What is the right power of $1/\eps$?

\paragraph{Hardness when the cost is small.}
Proposition~\ref{prop:smallcost} shows that the problem stays hard when $\qs_\alpha\ll V^*$ and no parts are shared, but in its instances the large cells are forced and the difficulty is a bin packing of what remains.
Is there a family of instances with $\qs_\alpha\ll V^*$ in which choosing the cells that nearly fill their row and column is hard, or can these cells always be fixed first in polynomial time?

\paragraph{Exact algorithms.}
Is there a $2^{o(\sqrt n)}$ algorithm for $\qs$, or a matching lower bound under ETH?

\paragraph{The $\ell_1$ distortion.}
We know $50/43\le c_1(\K_n)<2$; the lower bound comes from a computer-assisted computation for $n=7$ and is not claimed to be close to the truth.
Is $c_1(\K_n)$ bounded away from $2$, and does it converge?

\paragraph{More than two clusterings.}
The maximization problem has been studied for any number of marginals.
For $m$ clusterings the natural cost is the sum of the pairwise disagreements, and it is not clear that it decomposes over cells in a way that supports the charging of Section~\ref{sec:ptas}.

\section*{AI Disclosure}
The authors selected the research problems, set the main objectives, and guided the research strategy, including the decision to treat every $\alpha>1$ and the choice of which results to include.
Anthropic's Claude models, including Claude Fable~5.2, assisted with mathematical exploration, proof development and review, numerical checks, the Lean formalization, and manuscript preparation.
The authors take responsibility for the final content.

\bibliographystyle{plainurl}
\bibliography{refs}
\appendix
\section{Proof of Lemma~\ref{lem:y2}}\label{app:y2}

Recall that $\eta\le\tau\le\frac1{18}$, $\alpha\rho\le\bb\eta^2$ and $\rho\le\eta^2/2$.
Throughout, $x$ is the value of a typed cell in the optimal table $X$, $c$ its cost in $X$, $M$ the larger of its endpoints, $\tilde x$ its value in $Y_0$ and $Y_1$, and $v$ its value in $Y_2$, so $v=\tilde x$ if the cell is not shrunk and $v=x'$ otherwise.

\paragraph{(a) Lower bound on the values.}
If the cell is not shrunk, then by \eqref{eq:grid} $v=\tilde x>\eta M/(1+\rho)\ge\eta(1-\rho)M\ge\eta''M$.
If it is shrunk, an endpoint lies in a wide class, so $M>1/\rho$.
Then $\tilde x/(1+\rho)>\eta M/(1+\rho)^2>\eta/(\rho(1+\rho)^2)>1$, so $\lfloor\tilde x/(1+\rho)\rfloor\ge1$ and $x'$ is well defined; it is the grid value associated by \eqref{eq:grid} with the integer $\lfloor\tilde x/(1+\rho)\rfloor$.
Hence, using \eqref{eq:grid} twice,
\[
x'>\frac{1}{1+\rho}\Bigl(\frac{\tilde x}{1+\rho}-1\Bigr)>\frac{x}{(1+\rho)^3}-1>\eta M(1-3\rho)-\rho M=M\bigl(\eta-\rho(1+3\eta)\bigr)\ge M(\eta-2\eta^2),
\]
where we used $x>\eta M$, $1<\rho M$, $\rho\le\eta^2/2$ and $1+3\eta\le4$.
Cells cut by $C_{s^*}$ were removed, so both endpoints of a remaining typed cell lie in the same block.

\paragraph{(b) Capacity.}
The typed cells of a part $p$ in $Y_1$ have values $\tilde x\le x$ that sum to at most $p$.
If $p$ is in a wide class $t$, all of them are shrunk and $x'\le\tilde x/(1+\rho)$, so the sum is at most $p/(1+\rho)<(1+\rho)^t\le\ell_t$.
If $p$ is in a single-point class, then $p=\ell_t$, and shrinking only decreases values.

\paragraph{(c) Near cells.}
The near cells of $Y_0$ are those of $X$, and they are untouched by the cuts and by shrinking.
The claim is Lemma~\ref{lem:cells}(c), together with the fact that $Y_0$ contains no small cell of $X$.

\paragraph{(d) Loss.}
We compare $\Val(Y_2)$ with $\Val(X)$ cell by cell.
\begin{itemize}
\item A small cell of $X$ is absent from $Y_2$ and loses $x^\alpha\le\frac{2\tau}{1-\tau}c\le3\tau c$ by Lemma~\ref{lem:cells}(a).
\item The typed cells cut by $C_{s^*}$ lose at most $\tau\sum_{\text{typed}}c$ in total by \eqref{eq:cutloss}.
\item A typed cell that is kept and not shrunk loses $x^\alpha-\tilde x^\alpha\le2\eta c$ by Lemma~\ref{lem:cells}(b).
\item A typed cell that is kept and shrunk has $x-x'<x\bigl(1-(1+\rho)^{-3}\bigr)+1\le3\rho x+1$ by the chain in (a).
By the mean value theorem,
\[
x^\alpha-x'^\alpha\le\alpha x^\beta(x-x')\le3\alpha\rho\,x^\alpha+\alpha x^\beta .
\]
The first term is at most $3\alpha\rho\cdot\frac{2}{\bb\eta}c\le6\eta c$ by Lemma~\ref{lem:cells}(b).
For the second, write $x^\beta=x^{\beta-1}x$.
If $\beta\ge1$ then $x^{\beta-1}\le M^{\beta-1}$, and if $\beta<1$ then $x^{\beta-1}<(\eta M)^{\beta-1}$ because $x>\eta M$; in both cases $x^{\beta-1}\le\eta^{\bb-1}M^{\beta-1}$.
With $1<\rho M$ and Lemma~\ref{lem:cells}(b),
\[
\alpha x^\beta\le\alpha\eta^{\bb-1}\,\frac{xM^\beta}{M}<\alpha\rho\,\eta^{\bb-1}\,xM^\beta\le\alpha\rho\,\eta^{\bb-1}\cdot\frac{2}{\bb\eta}\,c\le2\eta^{\bb}c\le2\tau c .
\]
So a shrunk cell loses at most $(6\eta+2\tau)c\le8\tau c$.
\end{itemize}
Near cells lose nothing.
Every typed cell is charged at most $8\tau c$ individually and the typed cells together at most $\tau\sum c$ for the cut, and every small cell at most $3\tau c$.
By \eqref{eq:cellalpha} the total is at most $9\tau\,\OPT$.
\qed

\section{Proofs for Sections~\ref{sec:quad} and~\ref{sec:geom}}\label{app:quad}

For a table $X\in T(\lambda,\mu)$ let $s_i=\sum_{j<j'}x_{ij}x_{ij'}$ and $m_j=\sum_{i<i'}x_{ij}x_{i'j}$.
Expanding $\lambda_i^2=(\sum_jx_{ij})^2$ and $g(\lambda_i)$ gives
\begin{equation}\label{eq:split}
\cost(X)=\sum_is_i+\sum_jm_j,\qquad g(\lambda_i)=s_i+\sum_jg(x_{ij}),\qquad g(\mu_j)=m_j+\sum_ig(x_{ij}).
\end{equation}

\subsection{Proof of Theorem~\ref{thm:sandwich}}

\paragraph{$\qs\le B$ and the algorithm.}
Sort both partitions, pad them to a common length, and let $x_{ii}=\min(\lambda_i,\mu_i)$.
Distribute the surpluses $\lambda_i-\mu_i>0$ of the \emph{donor} rows over the deficits $\mu_j-\lambda_j>0$ of the \emph{receiver} columns by the north-west corner rule; the surpluses and the deficits have the same total.
A donor row $i$ has the cell $\mu_i$ and fragments $f_1,f_2,\dots$ with sum $u=\lambda_i-\mu_i$, so
\[
s_i=\mu_iu+\sum_{a<b}f_af_b=\mu_iu+\tfrac{1}{2}\Bigl(u^2-\sum_af_a^2\Bigr)\le\mu_iu+g(u)=g(\lambda_i)-g(\mu_i),
\]
using $f_a^2\ge f_a$.
Every other row has a single non-zero cell and $s_i=0$.
Columns are symmetric: a receiver column has $m_j\le g(\mu_j)-g(\lambda_j)$ and the other columns have $m_j=0$.
By \eqref{eq:split}, $\qs\le\cost(X)\le B$.
The table has fewer than $2k$ non-zero cells and is computed with $O(k\log k)$ operations.

\paragraph{$B\le2\cost(X)-\mathrm{rowdef}(X)-\mathrm{coldef}(X)$ for every table.}
Here $\mathrm{rowdef}(X)=\sum_i(\lambda_i-\max_jx_{ij})$ and $\mathrm{coldef}(X)=\sum_j(\mu_j-\max_ix_{ij})$.
For two multisets of the same size of non-negative reals, the sum of $|a-b|$ over matched pairs is minimized by matching in sorted order; hence $B$ is the smallest cost of a matching between the multisets $\{g(\lambda_i)\}$ and $\{g(\mu_j)\}$, each padded with zeros to size $k(\lambda)k(\mu)$, and this matching cost satisfies the triangle inequality.
We route through the multiset $\{g(x_{ij})\}$ of all cells and bound the cost of one matching between $\{g(\lambda_i)\}$ and $\{g(x_{ij})\}$.
For each row $i$ choose $j_i$ with $x_{ij_i}=\max_jx_{ij}$, match $g(\lambda_i)$ with $g(x_{ij_i})$, and match the other cells of the row with zeros.
By \eqref{eq:split} the cost in row $i$ is
\[
g(\lambda_i)-g(x_{ij_i})+\sum_{j\ne j_i}g(x_{ij})=s_i+2\sum_{j\ne j_i}g(x_{ij})=s_i+\sum_{j\ne j_i}x_{ij}^2-(\lambda_i-x_{ij_i}),
\]
and $\sum_{j\ne j_i}x_{ij}^2\le\sum_{j\ne j_i}x_{ij}x_{ij_i}\le s_i$.
So the first matching costs at most $2\sum_is_i-\mathrm{rowdef}(X)$, and symmetrically the second costs at most $2\sum_jm_j-\mathrm{coldef}(X)$.

\paragraph{Strictness.}
Let $X$ be optimal.
If $\mathrm{rowdef}(X)=\mathrm{coldef}(X)=0$, every row and every column has a single non-zero cell, so $X$ is a matching of equal parts and $\lambda=\mu$.
Otherwise $B\le2\qs-1$ by integrality.

\paragraph{Tightness.}
For $\lambda=(2m)$ and $\mu=(m,m)$ the only table is $(m\ m)$, of cost $m^2$, while $B=g(2m)-g(m)+g(m)=2m^2-m$.
\qed

\subsection{Proof of the cancellation in Lemma~\ref{lem:kernel}}

Let $\lambda'$ and $\mu'$ be obtained by removing a part $a$ from each.
We show $\max_{T(\lambda,\mu)}\Val=a^2+\max_{T(\lambda',\mu')}\Val$, where $\Val(X)=\sum x_{ij}^2$; since the constants differ by $a^2$, this gives $\qs(\lambda,\mu)=\qs(\lambda',\mu')$.
The inequality $\ge$ is clear.
For $\le$, let $X\in T(\lambda,\mu)$, let row $i$ and column $j$ have sum $a$, and write $x=x_{ij}$, $p_{j'}=x_{ij'}$ for $j'\ne j$, $q_{i'}=x_{i'j}$ for $i'\ne i$, so $\sum p_{j'}=\sum q_{i'}=u:=a-x$.
Let $\Sigma$ be the sum of the squares of the cells outside row $i$ and column $j$.
If $u=0$ the claim is immediate.
Otherwise delete row $i$ and column $j$ and add $t_{i'j'}=q_{i'}p_{j'}/u$ to cell $(i',j')$.
The result $Y$ is a real matrix with margins $(\lambda',\mu')$; by Section~\ref{sec:prelim} real and integer tables have the same maximum, so $\max_{T(\lambda',\mu')}\Val\ge\Val(Y)\ge\Sigma+\sum t_{i'j'}^2$.
With $P=\sum p_{j'}^2\le u^2$ and $Q=\sum q_{i'}^2\le u^2$ we get $\sum t^2=PQ/u^2\ge P+Q-u^2$, which is $(P-u^2)(Q-u^2)\ge0$.
Hence $a^2+\max_{T(\lambda',\mu')}\Val\ge a^2-u^2+P+Q+\Sigma\ge x^2+P+Q+\Sigma=\Val(X)$, because $a^2-u^2=2ax-x^2\ge x^2$.
\qed

\subsection{Enflo's inequality}

\begin{lemma}[\cite{enflo1970nonexistence}]\label{lem:enflo}
For every map $f$ from $\{0,1\}^D$ to a Hilbert space, the sum of $\|f(x)-f(\bar x)\|^2$ over the $2^{D-1}$ antipodal pairs $\{x,\bar x\}$ is at most the sum of $\|f(x)-f(y)\|^2$ over the edges $\{x,y\}$ of the cube.
\end{lemma}
\begin{proof}
For any four points, $\|p-r\|^2+\|q-s\|^2\le\|p-q\|^2+\|q-r\|^2+\|r-s\|^2+\|s-p\|^2$, because the difference of the two sides is $\|p-q+r-s\|^2$.
We use induction on $D$; for $D=1$ both sums are equal.
Let $D\ge2$ and write the vertices as $(x,\epsilon)$ with $x\in\{0,1\}^{D-1}$ and $\epsilon\in\{0,1\}$.
For each antipodal pair $\{x,\bar x\}$ of $\{0,1\}^{D-1}$ apply the inequality to $(x,0),(\bar x,0),(\bar x,1),(x,1)$ in this cyclic order.
Its two diagonals are antipodal pairs of $\{0,1\}^D$, and every antipodal pair of $\{0,1\}^D$ arises exactly once.
Its sides are an antipodal pair of each of the two subcubes $\epsilon=0$ and $\epsilon=1$ and the two edges between $(x,0),(x,1)$ and between $(\bar x,0),(\bar x,1)$, and every edge in direction $D$ arises exactly once.
Summing, and bounding the antipodal pairs of the two subcubes by their edges through the induction hypothesis, gives the claim.
\end{proof}

\subsection{The values in Proposition~\ref{prop:c1}}

A finite metric $d$ embeds into $\ell_1$ with distortion at most $c$ if and only if there are weights $w_S\ge0$ on the cuts $S$ with $d\le\sum_Sw_S\delta_S\le c\,d$ \cite{deza1997geometry}.
For $\K_n$ with $n\le7$ there are at most $2^{14}$ cuts, and the smallest $c$ is the optimum of a linear program.
We computed $\qs$ exactly for all pairs, solved the program, and converted the primal solution and the dual solution to exact rationals.
The primal certificate is a rational combination of cuts with distortion exactly $15/13$ for $n=5,6$ and $50/43$ for $n=7$; the dual certificate was verified against every cut in integer arithmetic.
The certificates, the script that produces them and a verifier that uses only exact integer arithmetic and no libraries are in the ancillary files (\texttt{anc/verify\_c1.py}).
The dual certificate is a symmetric integer array $g$ on pairs of partitions with $\sum_{i<j}g_{ij}\delta_S(p_i,p_j)\le0$ for every cut $S$.
Then $\sum_{i<j}g_{ij}d'(p_i,p_j)\le0$ for every $\ell_1$ metric $d'$, and $\qs\le d'\le c\,\qs$ forces $c\ge\sum_{g>0}g\,\qs\big/\sum_{g<0}|g|\,\qs$.
For $n=7$, number the partitions $p_{1}=(7)$, $p_{2}=(6,1)$, $p_{3}=(5,2)$, $p_{4}=(5,1^2)$, $p_{5}=(4,3)$, $p_{6}=(4,2,1)$, $p_{7}=(4,1^3)$, $p_{8}=(3^2,1)$, $p_{9}=(3,2^2)$, $p_{10}=(3,2,1^2)$, $p_{11}=(3,1^4)$, $p_{12}=(2^3,1)$, $p_{13}=(2^2,1^3)$, $p_{14}=(2,1^5)$, $p_{15}=(1^7)$.
The array is $g=3$ on \{7,14\}, \{11,13\}; $g=2$ on \{7,10\}, \{9,14\}; $g=1$ on \{2,5\}, \{2,14\}, \{5,14\}, \{6,9\}, \{6,13\}, \{7,8\}, \{7,9\}, \{8,12\}, \{10,12\}; $g=-1$ on \{2,6\}, \{2,8\}, \{5,6\}, \{5,8\}, \{6,7\}, \{6,10\}, \{8,10\}, \{8,13\}, \{12,13\}, \{12,14\}; $g=-2$ on \{6,12\}, \{9,10\}, \{9,12\}, \{10,13\}; $g=-3$ on \{7,11\}, \{7,13\}, \{10,11\}, \{11,14\}, \{13,14\}; and $g=0$ on the other pairs.
The ratio above equals $50/43$.
A metric $d$ on points $p_1,\dots,p_N$ is of negative type if $\sum_{i,j}b_ib_jd(p_i,p_j)\le0$ whenever $\sum_ib_i=0$.
For $n=5$, list the partitions as $(5),(4,1),(3,2),(3,1,1),(2,2,1),(2,1^3),(1^5)$ and take $b=(1,-1,-3,3,3,-2,-1)$: then $\sum_ib_i=0$ and $\sum_{i,j}b_ib_j\qs(p_i,p_j)=2>0$.
The failure passes to larger $n$ through the isometric copies of $\K_5$.

\end{document}